\documentclass[
  aps,
  prb,
  reprint,
  superscriptaddress,
  floatfix,
  nofootinbib
]{revtex4-2}

\usepackage[T1]{fontenc}
\usepackage[utf8]{inputenc}
\usepackage{lmodern}

\usepackage{graphicx}
\usepackage{xcolor}
\usepackage{amsmath}
\usepackage{booktabs}
\usepackage{placeins}
\usepackage{silence}

\usepackage[
  colorlinks=true,
  linkcolor=blue,
  citecolor=blue,
  urlcolor=blue
]{hyperref}

\begin{document}

\title{A comparative study of the three-band Emery and one-band Hubbard models for cuprates}

\author{Ping Xu}
\thanks{These authors contributed equally.}
\affiliation{Key Laboratory of Artificial Structures and Quantum Control (Ministry of Education),  School of Physics and Astronomy, Shanghai Jiao Tong University, Shanghai 200240, China}

\author{Xiaodong Wang}
\thanks{These authors contributed equally.}
\affiliation{Beijing National Laboratory for Condensed Matter Physics and Institute of Physics, Chinese Academy of Sciences, Beijing 100190, China}
\affiliation{School of Physical Sciences, University of Chinese Academy of Sciences, Beijing 100190, China}

\author{Shao-Hang Shi}
\thanks{These authors contributed equally.}
\affiliation{Beijing National Laboratory for Condensed Matter Physics and Institute of Physics, Chinese Academy of Sciences, Beijing 100190, China}
\affiliation{School of Physical Sciences, University of Chinese Academy of Sciences, Beijing 100190, China}

\author{Hui-Ke Jin}
\email{jinhk@shanghaitech.edu.cn}
\affiliation{School of Physical Science and Technology, ShanghaiTech University, Shanghai 201210, China}

\author{Kun Jiang}
\email{jiangkun@iphy.ac.cn}
\affiliation{Beijing National Laboratory for Condensed Matter Physics and Institute of Physics, Chinese Academy of Sciences, Beijing 100190, China}
\affiliation{School of Physical Sciences, University of Chinese Academy of Sciences, Beijing 100190, China}

\author{Zi-Xiang Li}
\email{zixiangli@iphy.ac.cn}
\affiliation{Beijing National Laboratory for Condensed Matter Physics and Institute of Physics, Chinese Academy of Sciences, Beijing 100190, China}
\affiliation{School of Physical Sciences, University of Chinese Academy of Sciences, Beijing 100190, China}

\author{Mingpu Qin}
\email{qinmingpu@sjtu.edu.cn}
\affiliation{Key Laboratory of Artificial Structures and Quantum Control (Ministry of Education),  School of Physics and Astronomy, Shanghai Jiao Tong University, Shanghai 200240, China}
\affiliation{Hefei National Laboratory, Hefei 230088, China}

\date{\today}

\begin{abstract}
In this work, we perform a comparative study of the two-dimensional three-band Emery model and the one-band Hubbard model. These two  models are closely related for cuprates by noting that the Emery model can be downfolded to a low-energy effective one-band Hubbard model via Zhang-Rice singlet. While both two models have been extensively studied, a comprehensive direct comparison of the properties of the two models is largely lacking. To address this issue, we employ the density matrix renormalization group (DMRG) method, supplemented by variational Monte Carlo (VMC), to investigate the ground states of both models on cylinders. We also use determinant quantum Monte Carlo (DQMC) to study the spectral function at finite temperature. We find that the two models yield qualitatively consistent charge, spin, and pairing correlations in both the hole- and electron-doped regimes. On the hole-doped side, both models develop partially filled stripe order, and the fillings of the stripe states are in agreement. On the electron-doped side, both models exhibit N\'eel antiferromagnetic correlations. Furthermore, the plaquette $d$-wave pairing symmetry previously reported in the $t'$-Hubbard model on width-four cylinders is also observed in the Emery model on width-four cylinders. In addition, DQMC simulations at $1/8$ hole doping show that, despite differences at high energies, the two models exhibit consistent low-energy single-particle dispersions near the Fermi level. Our results confirm that the two models host similar low-energy physics.

\end{abstract}

\maketitle
\raggedbottom

\section{Introduction}
Understanding the microscopic mechanism of unconventional superconductivity in cuprates remains
one of the central challenges in condensed matter and quantum many-body physics. Constructing appropriate
low-energy effective lattice models that capture the key physics of cuprates is essential for addressing this problem. Soon
after the discovery of the first cuprate superconductor~\cite{bednorzPossibleHighTc1986}, Emery proposed a three-band model, now commonly
referred to as the Emery model, to describe the low-energy electronic states of
the CuO$_2$ planes~\cite{emeryTheoryHighSuperconductivity1987}. By explicitly
retaining the Cu $d_{x^2-y^2}$ and ligand O $p_x$ and $p_y$ orbitals, together
with the charge-transfer energy and Cu--O hybridization, the Emery model captures
the charge-transfer character of the CuO$_2$ plane. It also captures the essential doping
asymmetry of cuprates: doped holes reside predominantly on O sites, whereas doped
electrons are concentrated on Cu sites.

The one-band Hubbard model was originally introduced in the 1960s
to describe electron correlations in narrow bands~\cite{hubbardElectronCorrelationsNarrow1963,gutzwillerEffectCorrelationFerromagnetism1963,kanamoriElectronCorrelationFerromagnetism1963}. Anderson proposed the one-band Hubbard model as an effective description of cuprates~\cite{andersonResonatingValenceBond1987} shortly after the discovery of first cuprate superconductor. Zhang and Rice subsequently showed
that the low-energy degrees of freedom of the three-band Emery model can be
mapped onto an effective one-band Hubbard or $t$-$J$ model through the Zhang--Rice singlets~\cite{zhangEffectiveHamiltonianSuperconducting1988,2026arXiv261221846Z}.
This mapping provides support for the validity of the one-band Hubbard model as the effective model for cuprates even though doped
holes in the underlying three-band description reside mainly on O sites.
Ab initio downfolding calculations can also be employed to derive effective one-band
Hubbard models from the three-band Emery model, including hopping terms beyond
nearest neighbors~\cite{hybertsenRenormalizationDensityfunctionalTheory1990,andersenLDAEnergyBands1995,pavariniBandStructureTrend2001,hirayamaAbInitioEffective2018,hirayamaEffectiveHamiltonianCuprate2019}.

Both the three-band Emery model~\cite{whiteDopingAsymmetryStriping2015a,chiciakMagneticChargeOrders2020,cuiGroundStatePhase2020,maiPairingCorrelationsCuprates2021,jiangPairDensityWave2023} and the one-band
Hubbard model~\cite{PhysRevX.5.041041,zhengStripeOrderUnderdoped2017,xuCoexistenceSuperconductivityPartially2024a,PhysRevB.109.085121,chungPlaquetteOrdinaryDwave2020,PhysRevX.10.031016,PhysRevResearch.4.013239,annurev:/content/journals/10.1146/annurev-conmatphys-090921-033948,annurev:/content/journals/10.1146/annurev-conmatphys-031620-102024} have
been extensively studied in the literature. Superconducting, stripe and other instabilities have
been reported in both models using a variety of methods~\cite{PhysRevLett.110.216405,whiteDopingAsymmetryStriping2015a,maiFluctuatingChargeDensity2024,jiangPairDensityWave2023,ponsioenSuperconductingStripesHoledoped2023,zhengStripeOrderUnderdoped2017,xuCoexistenceSuperconductivityPartially2024a,darmawanStripeSuperconductingOrder2018,Shi2026VPQMC,Wu2026stripe}.
However, detailed comparisons of the ground-state properties and spectral function of the two models with parameters for real cuprate materials 
remain limited~\cite{schuttlerSingleMultiOrbital1989,jeckelmannComparisonDifferentLadder1998,macridinPhysicsCupratesTwoBand2005,hankeThreeBandHubbardModel2010,avellaEmeryHubbardModel2013,maiOrbitalStructureEffective2021,sheshadriConnectingOneBand2023,zhaoEnhancedSuperconductingCorrelations2025,vucicevicHubbardVsEmery2026,jiangDensityMatrixRenormalization2023}.

In this work, we perform such a comparison. We compare the ground state properties on four-leg and six-leg cylinders
using large scale density matrix renormalization group (DMRG)~\cite{white1992dmrg,white1993dmrg} method and supplement the results with variational Monte Carlo (VMC) calculations. We also compare the spectral function with determinant quantum
Monte Carl (DQMC) calculations. We calculate the ground-state spin, charge, and
pairing correlations of both the Emery and one-band $t'$-Hubbard models. On the
hole-doped side, both models develop partially filled stripe order with fillings
close to $1/2$; on the electron-doped side, both retain N\'eel antiferromagnetic
correlations. These findings are consistent with the typical experimental phase diagram of cuprates~\cite{RevModPhys.84.1383,Xiang_Wu_2022}. The special plaquette $d$-wave pairing
symmetry on four-leg cylinders previously reported in the one-band $t'$-Hubbard model~\cite{chungPlaquetteOrdinaryDwave2020} is also observed in the Emery model on four-leg cylinders.
For the different parameter sets of the Emery model commonly adopted in the literature for cuprates, the
ground-state properties also agree qualitatively. In addition, we calculate the spectral function of both models with DQMC at $1/8$ hole doping and find that, despite differences at high energies, the two models exhibit consistent low-energy single-particle dispersions near the Fermi level. Taken together, these results indicate that the two models likely exhibit qualitatively consistent low-energy physics.

The rest of the paper is organized as follows. Section~\ref{sec:models} defines the
one-band $t'$-Hubbard and three-band Emery Hamiltonians, specifies the model
parameters, system geometries, boundary conditions, pinning
fields, physical quantities studued in this work, and numerical methods used. Section~\ref{sec:results} presents the comparison of spin and charge densities and stripe fillings, the comparison of
pairing correlations on four-leg and six-leg cylinders, followed by the comparison of the spectrum function. Section~\ref{sec:conclusion} summarizes the main conclusions.

\begin{figure*}[t]
\centering
\includegraphics[width=0.97\textwidth]{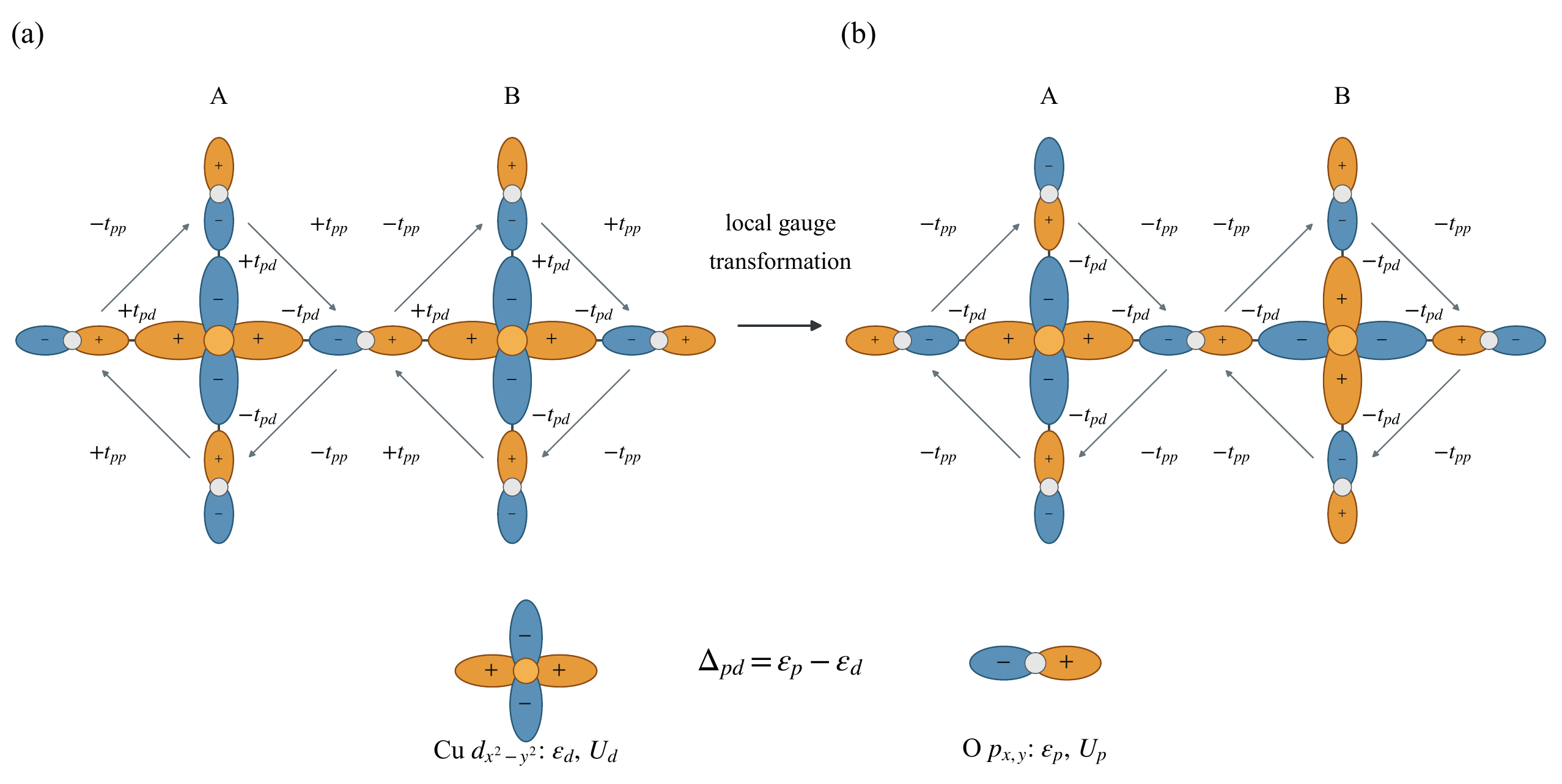}
\caption{Gauge-equivalent hopping conventions for the three-band Emery model. Orange and blue
denote opposite orbital phases. Panel (a) shows the original convention, whereas
panel (b) shows the convention after the local gauge transformation, for which all Cu--O and O--O hopping matrix
elements are spatially uniform and negative, with coefficients $-t_{pd}$ and
$-t_{pp}$, respectively, in the hole representation.}
\label{fig:emery-model-schematic}
\end{figure*}

\section{Models and methods}
\label{sec:models}

\begin{table}[b!]
\centering
\caption{Different parameter sets in the literature for the Emery model in units of the corresponding
Cu--O hopping $t_{pd}$. Set A is from Ref.~\cite{whiteDopingAsymmetryStriping2015a}; set B is obtained from set A by
setting $V_{pd}=V_{pp}=0$ to study the effect of these parameters; and set C is from Ref.~\cite{vitaliMetalinsulatorTransitionGround2019}, with their values divided by
$t_{pd}=1.2$~eV.}\label{tab:emery-params}
\begingroup
\small
\setlength{\tabcolsep}{0pt}
\begin{tabular*}{\columnwidth}{@{\extracolsep{\fill}}cccccccc@{}}
\toprule
Set & $t_{pd}$ & $t_{pp}$ & $U_d$ & $U_p$ & $V_{pd}$ & $V_{pp}$ & $\Delta_{pd}$ \\
\midrule
A & 1.0 & 0.5 & 8 & 3 & 1 & 0.75 & 3 \\
B & 1.0 & 0.5 & 8 & 3 & 0 & 0 & 3 \\
C & 1.0 & 0.583 & 7 & 1.667 & 0 & 0 & 3.667 \\
\bottomrule
\end{tabular*}
\endgroup
\end{table}

\subsection{Hamiltonians}
This subsection defines the one-band $t'$-Hubbard and three-band Emery Hamiltonians, specifies the parameter sets used for each model, and introduces the geometries of the studied systems and the details of the boundary pinning fields.

\subsubsection{One-band \texorpdfstring{$t'$}{t'}-Hubbard model}
The Hamiltonian of the $t'$-Hubbard model is defined as
\begin{equation}
\begin{aligned}
H_{\rm Hub} ={}&-t\sum_{\langle ij\rangle,\sigma}
\left(c^{\dagger}_{i\sigma}c_{j\sigma}+\mathrm{h.c.}\right) \\
&-t'\sum_{\langle\langle ij\rangle\rangle,\sigma}
\left(c^{\dagger}_{i\sigma}c_{j\sigma}+\mathrm{h.c.}\right) \\
&+U\sum_i n_{i\uparrow}n_{i\downarrow}.
\end{aligned}
\label{eq:h1band}
\end{equation}
Here $c^{\dagger}_{i\sigma}$ creates an electron with spin $\sigma$ on site $i$, and $n_{i\sigma}=c^{\dagger}_{i\sigma}c_{i\sigma}$.
The brackets $\langle ij\rangle$ and $\langle\langle ij\rangle\rangle$ denote
nearest-neighbor and next-nearest-neighbor pairs on the square lattice.
We use $t$ as the energy unit and take $t'=-0.2$ and $U=8$, a
cuprate-relevant strong-coupling parameter set commonly adopted~\cite{hirayamaAbInitioEffective2018,xuCoexistenceSuperconductivityPartially2024a}.

\subsubsection{Three-band Emery model}
The Hamiltonian for the three-band Emery model in the hole
representation is~\cite{emeryTheoryHighSuperconductivity1987,varmaChargeTransferExcitations1987,whiteDopingAsymmetryStriping2015a,vitaliMetalinsulatorTransitionGround2019,chiciakMagneticChargeOrders2020,meiMagneticElectronHoleAsymmetry2025}:
\begin{align}
H_{\rm Emery} ={}&t_{pd}\sum_{\langle ij\rangle,\sigma}
\left(d^{\dagger}_{i\sigma}p_{j\sigma}+\mathrm{h.c.}\right) \nonumber \\
&t_{pp}\sum_{\langle jj'\rangle,\sigma}
\left(p^{\dagger}_{j\sigma}p_{j'\sigma}+\mathrm{h.c.}\right) \nonumber \\
&+\Delta_{pd}\sum_{j,\sigma} n^p_{j\sigma}
+U_d\sum_i n^d_{i\uparrow}n^d_{i\downarrow} \nonumber \\
&+U_p\sum_j n^p_{j\uparrow}n^p_{j\downarrow}
+V_{pd}\sum_{\langle ij\rangle}n^d_i n^p_j \nonumber \\
&+V_{pp}\sum_{\langle jj'\rangle}n^p_j n^p_{j'} .
\label{eq:hemery}
\end{align}
The reference state is
the Cu 3d$^{10}$ and O 2p$^6$ state where the Cu $d_{x^2-y^2}$ orbital and the O
$p_x$ and $p_y$ orbitals are fully filled.
In Eq.~\eqref{eq:hemery}, $d^{\dagger}_{i\sigma}$ creates a hole with spin $\sigma$ in the Cu
$d_{x^2-y^2}$ orbital on a Cu site $i$, while $p^{\dagger}_{j\sigma}$ creates a hole in
an O $p_x$ or $p_y$ orbital on oxygen site $j$. We define
$n^d_{i\sigma}=d^{\dagger}_{i\sigma}d_{i\sigma}$,
$n^p_{j\sigma}=p^{\dagger}_{j\sigma}p_{j\sigma}$,
$n^d_i=\sum_\sigma n^d_{i\sigma}$, and $n^p_j=\sum_\sigma n^p_{j\sigma}$.
The onsite energy of Cu is set as the energy reference and $\Delta_{pd}=\epsilon_p-\epsilon_d$
is the Cu--O charge-transfer energy. The brackets $\langle ij\rangle$ denote Cu--O
bonds in the $t_{pd}$ and $V_{pd}$ terms, while $\langle jj'\rangle$ denotes neighboring
O--O bonds in the $t_{pp}$ and $V_{pp}$ terms.

A conventional choice for the sign of $t_{pd}$ and $t_{pp}$~\cite{whiteDopingAsymmetryStriping2015a,meiMagneticElectronHoleAsymmetry2025} is shown in Fig.~\ref{fig:emery-model-schematic}(a),
where the hopping signs depend on the bond direction.
But through a local rotation of the orbitals of Cu and O, the signs of $t_{pd}$ and $t_{pp}$ can be changed to be uniform as
shown in Fig.~\ref{fig:emery-model-schematic}(b).


Table~\ref{tab:emery-params} summarizes the three Emery-model parameter sets considered in this work. Set A is adopted from the DMRG study~\cite{whiteDopingAsymmetryStriping2015a}. Taking $t_{pd}=1.3$~eV converts the ratios in
Table~\ref{tab:emery-params} to values close to the constrained-density-functional
estimates for La$_2$CuO$_4$ reported in~\cite{hybertsenCalculationCoulombinteraction1989}; $V_{pp}$ is the only
additional interaction. Set B is obtained from set A by setting
$V_{pd}=V_{pp}=0$ while keeping all other parameters fixed, thereby isolating
the effects of the intersite Coulomb interactions.

Set C is obtained by normalizing the La$_2$CuO$_4$ parameterization of~\cite{vitaliMetalinsulatorTransitionGround2019} by
$t_{pd}=1.2$~eV. Relative to set A, set C has smaller $U_d$ and $U_p$, larger $t_{pp}$ and $\Delta_{pd}$, and no intersite Coulomb interactions. Thus, sets A and C represent two
literature-based La$_2$CuO$_4$ parameterizations, whereas set B provides a
controlled comparison to study the effects of $V_{pd}$ and $V_{pp}$. Together, these sets
probe a relatively large charge-transfer-energy, La-family-like regime. This
material scope is consistent with the larger Cu--O level separation obtained
for La$_2$CuO$_4$ than for HgBa$_2$CuO$_4$ in multiscale ab initio
downfolding~\cite{hirayamaAbInitioEffective2018} and with material-dependent
effective parameters inferred from spectroscopy and magnetic scattering~\cite{sheshadriConnectingOneBand2023}.

\begin{table*}[t]
\centering
\caption{Comparison of the ground states of the $t'$-Hubbard model and the Emery model. e (h) indicates electron (hole) doping. The fractional number before ``stripe'' is the filling of the stripe state. The number in parentheses indicates that the stripe state with this filling has a very close energy. AFM denotes N\'eel antiferromagnetic correlation. For the Emery model, different parameter sets give almost the same ground state with minor differences in the fillings of the stripes. We can find that the ground states are consistent between the $t'$-Hubbard model and the Emery model for both electron and hole dopings with different system sizes.}
\label{tab:spin-charge-configurations}
\begingroup
\small
\renewcommand{\arraystretch}{1.13}
\setlength{\tabcolsep}{0pt}
\begin{tabular*}{\textwidth}{@{\extracolsep{\fill}}cccccc@{}}
\toprule
Size & Doping & Hubbard & Emery A & Emery B & Emery C \\
\midrule
$4\times16$ & e-$1/8$ & AFM & AFM & AFM & AFM \\
$4\times16$ & h-$1/8$ & $1/2$-stripe & $1/2$-stripe & $1/2$-stripe & $1/2$-stripe \\
$4\times24$ & e-$1/6$, e-$1/8$, e-$1/12$ & AFM & AFM & AFM & AFM \\
$4\times24$ & h-$1/12$, h-$1/8$, h-$1/6$ & $1/2$-stripe & $1/2$-stripe & $1/2$-stripe & $1/2$-stripe \\
$6\times16$ & e-$1/8$ & AFM & AFM & AFM & --- \\
$6\times16$ & h-$1/8$ & $2/3$-stripe & $1/2(2/3)$-stripe & $2/3$-stripe & $2/3$-stripe \\
$6\times24$ & h-$1/8$ & $3/5(3/4)$-stripe & $1/2(3/5)$-stripe & $3/5(3/4)$-stripe & $3/5(3/4)$-stripe \\
\bottomrule
\end{tabular*}
\endgroup
\end{table*}

For ground state calculations, we study systems with cylindrical geometry in this work in which periodic (open) boundary conditions are imposed along the short (long) direction, which is favorable for DMRG calculations. We also perform VMC calculations as a cross-check of the results.  For finite temperature spectral calculations with DQMC, we implement periodic boundary conditions on all clusters. We denote system sizes as $L_x\times L_y$. In the ground state calculation, we study cylinders with circumference $L_x=4,6$ and length $L_y=16,24$ for which DMRG can provide reliable ground state.
To achieve fine momentum resolution along the high-symmetry path $\Gamma \to X \to M \to \Gamma$ in the finite-temperature spectral calculations, we perform DQMC simulations on three $96$-unit-cell periodic cluster geometries: $24\times 4$ and $4\times 24$ clusters aligned with the lattice axes to sample $\Gamma \to X$ and $X \to M$, respectively, together with a tilted cluster defined by period vectors $\mathbf{L}_1 = 4(1,-1)$ and $\mathbf{L}_2 = 12(1,1)$ (in lattice units) to sample $M \to \Gamma$.

In ground state calculations, weak antiferromagnetic pinning fields with strength $h_{\rm pin}=0.1$ are applied on the left open edge of cylinders to probe the local spin density, following standard pinned-cylinder practice~\cite{whiteDopingAsymmetryStriping2015a,xuCoexistenceSuperconductivityPartially2024a}.

\subsection{Staggered spin and hole densities}
{
For the $t'$-Hubbard model, the staggered spin density and local hole density are defined as
\begin{align}
m_i = (-1)^{i_x+i_y}\langle S_i^z\rangle, \qquad
n_{h,i} = 1-\sum_\sigma\langle n_{i\sigma}\rangle .
\label{eq:momenthole1b}
\end{align}
Here $m_i$ tracks the staggered spin density induced by the edge pinning fields, while $n_{h,i}$ measures the local hole density relative to one electron per site.

In the Emery model, the same staggered-spin definition is applied to Cu sites. Notice that the Emery Hamiltonian in Eq.~\eqref{eq:hemery} is defined in the hole representation. Follow the convention in the literature~\cite{whiteDopingAsymmetryStriping2015a}, we measure the orbital-resolved change in hole occupation relative to the values for the half-filled state of the same system as
\begin{align}
\delta n^a_{h,i} &=
\sum_\sigma\langle n^a_{i\sigma}\rangle_{\rm doped}
-\sum_\sigma\langle n^a_{i\sigma}\rangle_{0},
\qquad a=d,p_x,p_y .
\label{eq:spinhole3b}
\end{align}
The subscript $0$ denotes the half-filled reference in which the $d_{x^2-y^2}$ orbital on a Cu site is close to half filling while the $p$ orbital on an O site is close to full filling. Positive (negative) values denote hole accumulation (depletion).
}

\subsection{Pairing correlations}
A singlet pairing operator for a nearest-neighbor bond is defined as follows (for the Emery model, we consider only Cu--Cu
bonds):
\begin{align}
\Delta_\alpha^\dagger({\bf r})=
\frac{1}{\sqrt{2}}\left(
 a_{{\bf r}\uparrow}^\dagger a_{{\bf r}+\hat\alpha,\downarrow}^\dagger
-a_{{\bf r}\downarrow}^\dagger a_{{\bf r}+\hat\alpha,\uparrow}^\dagger
\right),
\label{eq:pairdef}
\end{align}
where $\alpha=x,y$ and $a$ represents the electron annihilation operator $c$ in the Hubbard model and the Cu hole annihilation operator $d$ in the Emery model. Throughout, $x$ denotes the periodic (circumferential) cylinder direction and $y$ the open (longitudinal) direction. For a fixed reference bond
$({\bf r}_0,\alpha)$, the pairing correlation function is defined as
\begin{align}
\Phi_{\alpha\beta}({\bf r}- {\bf r}_0)
=\left\langle
\Delta_\alpha^\dagger({\bf r}_0)\Delta_\beta({\bf r})
\right\rangle,
\qquad \alpha,\beta\in\{x,y\} .
\label{eq:paircorr}
\end{align}
Here the first index $\alpha$ denotes the orientation of the fixed reference bond, whereas the second index
$\beta$ denotes the orientation of the target bond. 

\subsection{Density-matrix renormalization group}
\label{sec:dmrg}
We perform DMRG calculations~\cite{white1992dmrg,white1993dmrg} of both the $t'$-Hubbard and the Emery models on the cylinders specified above, using bond dimensions up to $D=22000$. We assess convergence by increasing $D$ and examining the energies, spin and hole densities, and pairing correlations.
Competing stripe states are compared using their finite-$D$ energies and linear extrapolations to zero truncation error limit.
The finite-$D$ and extrapolated density and pairing results are provided in Figs.~S15--S17 and S19--S21 in the Supplementary Materials.

\subsection{Variational Monte Carlo}
\label{sec:vmc}

We use VMC to study the single-band Hubbard and three-band Emery models at fixed particle number in the  $S^z_{\mathrm{tot}}=0$ sector. For an occupation configuration $C$, the trial wave function is $\Psi(C)=\mathcal{P}_G(C)\mathcal{P}_J(C)\Phi_{\mathrm{BF}}(C)$, where the Gutzwiller and Jastrow factors account for on-site and inter-site density correlations, respectively~\cite{Gutzwiller1963,Jastrow1955}. We construct the determinant amplitude $\Phi_{\mathrm{BF}}(C)$ by applying occupation-dependent backflow corrections to the orbitals of a mean-field reference state $|\phi_0\rangle$~\cite{Tocchio2008}. For the Emery model, we use separate Gutzwiller parameters for Cu and O and distinguish Cu--Cu, Cu--O, and O--O Jastrow correlations.

For each model and filling, we optimize competing states within the same variational space, starting from either a N\'eel pattern or stripe patterns with different periods and centers. The local charge and magnetic fields vary independently from column to column and, in the Emery model, are resolved by orbital. We optimize the variational parameters using stochastic reconfiguration~\cite{Sorella2001}. With these parameters fixed, we compare the energies of the optimized states and characterize their spatial order through the local charge and spin densities.

\subsection{Determinant Monte Carlo for spectrum}
\label{sec:dmc}
We use finite-temperature DQMC~\cite{BSS1981,DQMC1989White, AssaadEvertz2008,li2019review} to compute the imaginary-time
Green's function $G(\mathbf{k},\tau)$, defined as
\begin{equation}
G(\mathbf{k},\tau) =
\sum_a \langle c_{\mathbf{k}a}(\tau)c^{\dagger}_{\mathbf{k}a}(0)\rangle,
\qquad 0<\tau<\beta,
\end{equation}
where $a$ is the orbital index and the spin index is suppressed. The simulations are performed at
$1/8$ hole doping, with $\beta t=3.0$ for the $t'$-Hubbard model and
$\beta t_{pd}=7.0$ for the Emery model.  These choices correspond to comparable effective physical temperatures when converted to $\mathrm{eV}$ using the hopping scales of the $t'$-Hubbard and Emery models obtained from the \textit{ab initio} downfolding procedure in Ref.~\cite{hirayamaEffectiveHamiltonianCuprate2019}. We obtain the real-frequency single-particle spectral function
$A_{\mathrm{e}}(\mathbf{k},\omega)$ in the electron representation using
stochastic analytic continuation~\cite{ShaoSandvik2023,Beach2004} of $G(\mathbf{k},\tau)$ (for the
three-band Emery model, the analytical continuation directly yields the hole spectral
function, which we convert using
$A_{\mathrm{e}}(\mathbf{k},\omega)=A_{\mathrm{h}}(-\mathbf{k},-\omega)$).
For the Emery model, we use parameter set B (Table~\ref{tab:emery-params}).

\section{Results}
\label{sec:results}
In this section, we first compare the spin and hole densities and pairing correlations of the $t'$-Hubbard and Emery models. We then show the comparison of the spectrum function. The DMRG results presented in the main text are extrapolated from finite-bond-dimension data to the zero truncation error limit. The extrapolations can be found in the Supplementary Materials. We only show results for representative systems in the main text. More results for other system sizes and parameter sets for Emery model can be found in the Supplementary Materials. 

\subsection{Spin and charge densities}


Table~\ref{tab:spin-charge-configurations} summarizes the spin and charge for the two models with both spin and charge doping on width 4 and width 6 cylinders with different lengths. From Table~\ref{tab:spin-charge-configurations}, we can first find that the Emery model with different parameter sets gives consistent ground states with minor discrepancies in the filling of the stripe state in the hole-doped regime. Overall, we find that the ground states of the $t'$-Hubbard model and the Emery model are in agreement. 

\begin{figure*}[!tp]
\centering
\includegraphics[width=\textwidth,height=0.74\textheight,keepaspectratio]{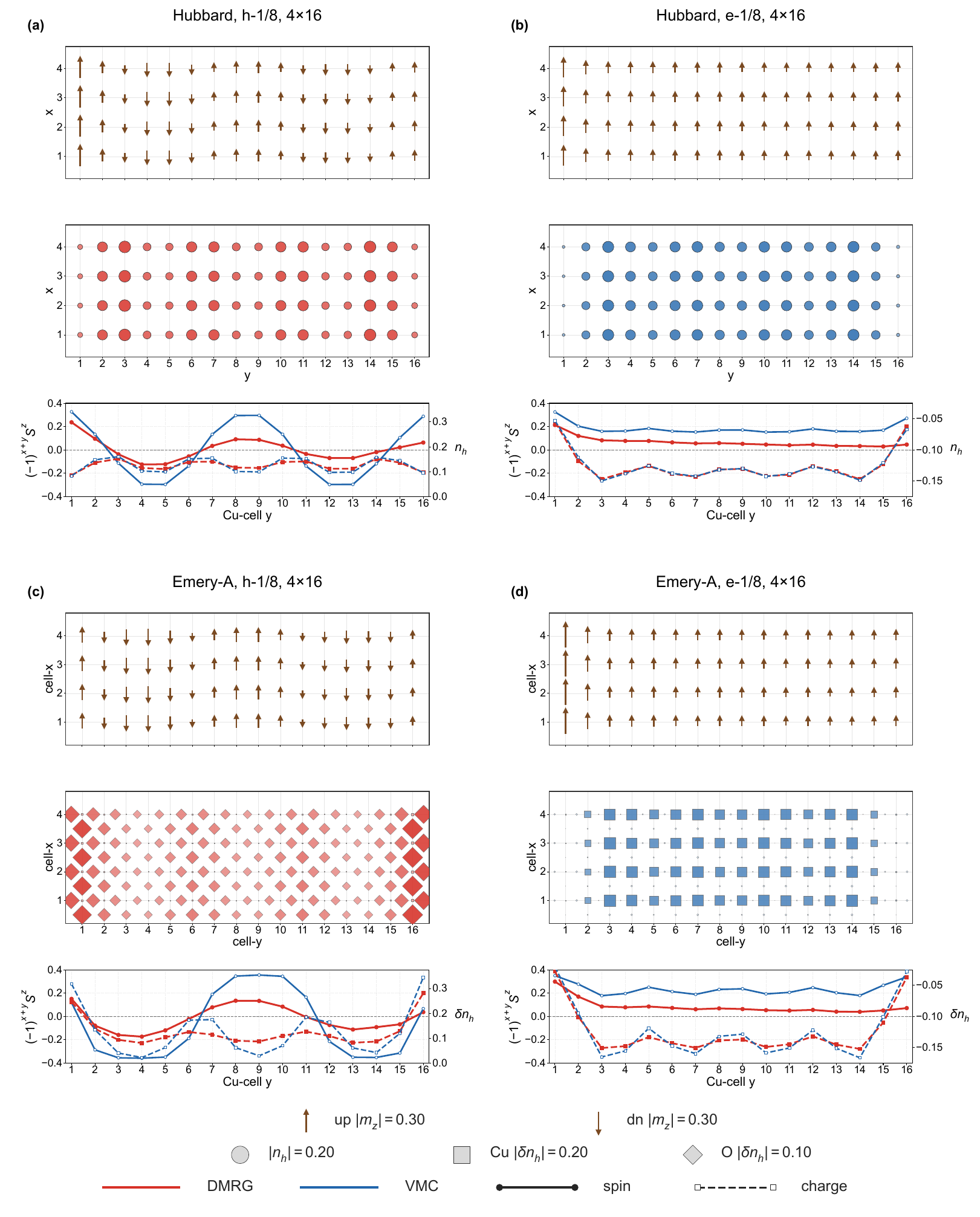}
\caption{Staggered spin-density and hole-density configurations on $4\times16$ cylinders. Panels (a,b) show the $t'$-Hubbard model at $1/8$ hole and electron doping, respectively; panels (c,d) show the corresponding Emery-A results. The upper and middle panels of (a,b,c,d) show the extrapolated DMRG results for spin and hole densities. The spin density is represented by arrows and the hole density is represented by circles ($t'$-Hubbard), squares (Cu in the Emery model) and diamonds (O in the Emery model). The spin and hole (charge) densities are scaled for better visibility. Red and blue density markers denote positive and negative values, respectively. See the main text for more details. In the lowest panel of (a,b,c,d), red (blue) lines denote the (non-scaled) DMRG (VMC) results, which agree qualitatively. Both the staggered-spin-density and hole-density curves are averaged along the periodic direction. At $1/8$ hole doping, both the $t'$-Hubbard and the Emery models show half-filled stripes; at $1/8$ electron doping, both show N\'eel antiferromagnetism. }
\label{fig:mn-416-config-profile-composite}
\end{figure*}

\begin{figure*}[!tp]
\centering
\includegraphics[width=\textwidth,height=0.80\textheight,keepaspectratio]{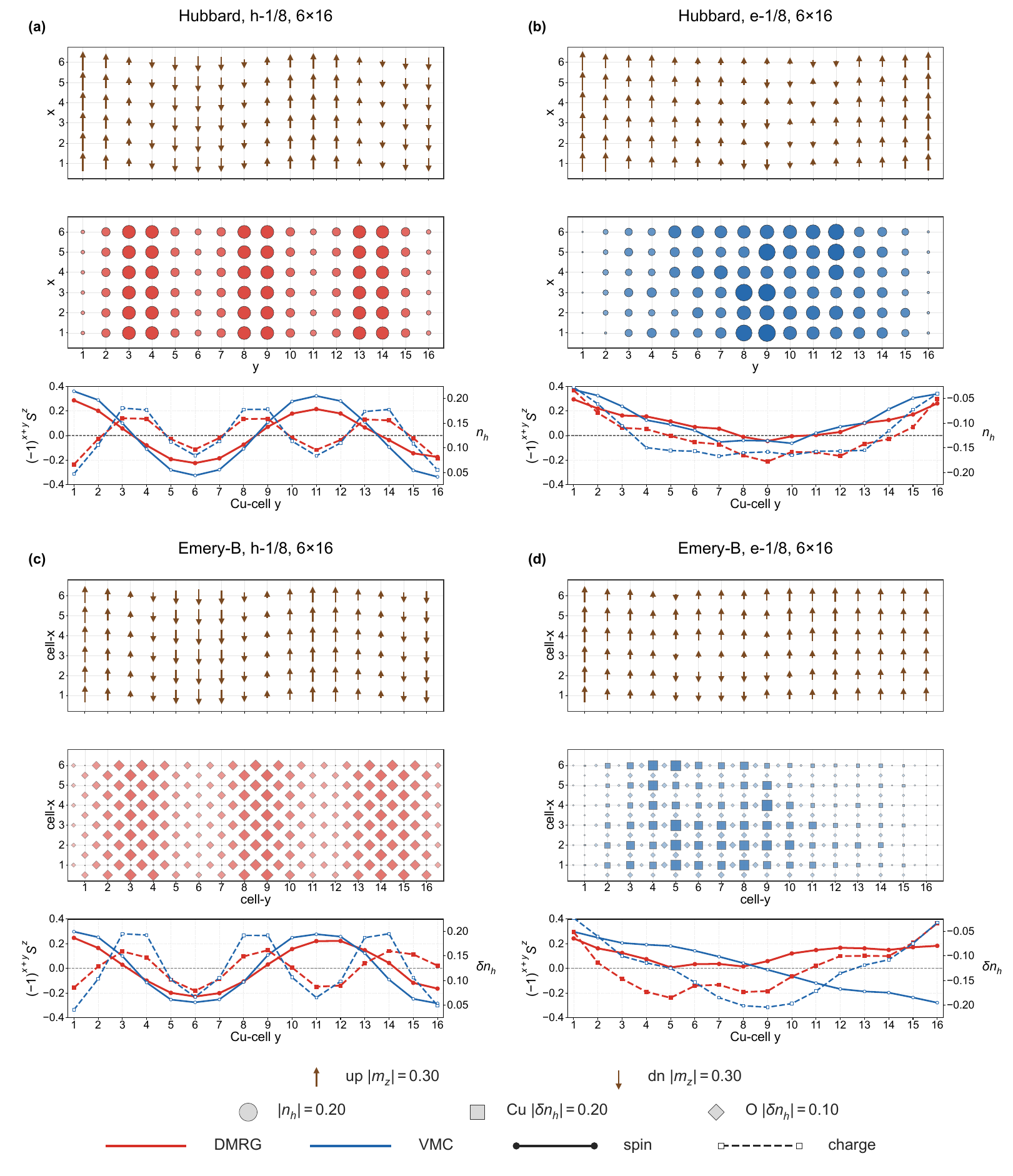}
\caption{Same as in Fig.~\ref{fig:mn-416-config-profile-composite} but for $6 \times 16$ cylinders. At $1/8$ hole doping, both models show $2/3$-filled stripes; at $1/8$ electron doping, both show Neel anti-ferromagnetic correlation with possible domains.}
\label{fig:mn-616-config-profile-composite}
\end{figure*}

In Figs.~\ref{fig:mn-416-config-profile-composite} and \ref{fig:mn-616-config-profile-composite}, we show the spin and charge densities for $4\times16$ and $6\times16$ systems, respectively. In these figures, circular markers show the Hubbard site density $n_{h,i}$ defined in Eq.~\eqref{eq:momenthole1b}, whereas square and diamond markers show the orbital-resolved Emery changes (Cu and O, respectively) $\delta n^a_{h,i}$ defined in Eq.~\eqref{eq:spinhole3b}. Upward (downward) arrows indicate positive (negative) values of $m_z$. In these figures, both the spin and hole (charge) densities are scaled for better visibility. The visible arrow-shaft length scales as $|m_z|^{5/4}$, while marker area encodes the plotted density magnitude through the power-law factor $(|q|/q_{\rm ref})^p$, where $q=n_{h,i}$ for the $t'$-Hubbard model and $q=\delta n^a_{h,i}$ for the Emery model. We use $q_{\rm ref}=0.20$ and $p=2.8$ for Hubbard and Cu site in the Emery model,
and $q_{\rm ref}=0.10$ and $p=1.4$ for O site in the Emery model.
The staggered-spin-density and hole-density curves are obtained by averaging along the
periodic direction. The Hubbard hole-density curves show
$n_h(y)=L_x^{-1}\sum_x n_{h,(x,y)}$, whereas the Emery curves show the change in total hole
occupation per CuO$_2$ cell, averaged along the periodic direction of the cylinder,
$\delta n_h^{\rm cell}(y)$. Shared O orbitals contribute
half their weight to each adjacent cell, while outer-edge
O orbitals contribute their full weight to the terminal cell. 
Positive (negative) values denote hole accumulation (depletion) relative to
half filling.

On the $4\times16$ cylinders in Fig.~\ref{fig:mn-416-config-profile-composite},
both the $t'$-Hubbard and the Emery model with parameter set A form a half-filled stripe at $1/8$ hole doping, whereas
both show N\'eel AFM correlations at $1/8$ electron doping. The Emery model with parameter set B and C also give similar results.
The same hole--electron asymmetry appears in the $4\times24$ calculations (see Fig.~S1 in the Supplementary Materials) at dopings $\delta=1/12$, $1/8$, and $1/6$: the hole-doped states form half-filled stripes, while the electron-doped states remain Neel antiferromagnetic.

On the $6\times16$ cylinders in
Fig.~\ref{fig:mn-616-config-profile-composite}, the ground states of both the $t'$-Hubbard and the Emery model with parameter set B
exhibit a $2/3$-filled stripe at $1/8$ hole doping; at $1/8$ electron doping,
both ground states show N\'eel antiferromagnetic correlations with possible domains. The Emery model with parameter set A and C show similar ground state, with the stripe states with filling $2/3$ and $1/2$ close in energy, indicating the stripe state is not rigid and the wave-length can fluctuate~\cite{xuCoexistenceSuperconductivityPartially2024a}. Details for the comparisons of the ground states of the Emery model with different parameters are provided in Figs.~S2--S7 in the Supplementary Materials.

The blue staggered-spin-density and hole-density curves in Figs.~\ref{fig:mn-416-config-profile-composite} and \ref{fig:mn-616-config-profile-composite} are VMC results obtained for the exactly same system (same system sizes, boundary conditions, and pinning fields) as the corresponding DMRG calculations. We can find that the VMC results agree with the DMRG results qualitatively. The VMC and extrapolated DMRG energies are compared in Table~S1 in the Supplementary Materials.

On $6\times24$ cylinders at $1/8$ hole doping, both the $t'$-Hubbard model and Emery
models with parameter set A, B, and C show stripe state with filling $3/5$, with competing
stripe states with filling $1/2, 3/4$ close in energy. These results are consistent with
the results in~\cite{xuCoexistenceSuperconductivityPartially2024a}. Details can be found in
Figs.~S8--S14 in the Supplementary Materials. 


Across the hole-doped cylinders studied, the two models exhibit
qualitatively consistent stripe state. All electron-doped states considered here
show Neel antiferromagnetic correlations in both models. This stripe order is consistent with previous ground-state calculations of the three-band and one-band
Hubbard models~\cite{whiteDopingAsymmetryStriping2015a,zhengStripeOrderUnderdoped2017}. The persistence of antiferromagnetic correlation on the
electron-doped side is consistent with the typical phase diagram of cuprates~\cite{RevModPhys.84.1383}.

It should be noticed that recent studies~\cite{gu_hubbard_2025,2kq2-5g5q} show that for systems with PBC in both directions,
the stripe state in $t'$-Hubbard with the rivers of hole stretching along the longer direction is favorable in energy. In our
study here, cylindrical geometer introduce a bias to favor stripe state with rivers of hole in the shorter
direction because translational symmetry in the longer direction is explicitly broken.

\subsection{Pairing correlations}
We characterize pairing correlations through the relative signs and relative magnitudes
of the real-space pairing correlations
$\Phi_{\alpha\beta}$ defined in Eq.~\eqref{eq:paircorr}. Figs.~\ref{fig:pair-416-config-line-refx-4x2} and \ref{fig:pair-616-config-line-refx-4x2} present these correlations on $4\times16$ and $6\times16$ cylinders, respectively. In each figure, the upper plots map $\Phi_{\alpha\beta}$ in real space relative to the green
$x$-oriented reference bond, and the lower plots show the decay of the pairing correlations $|\Phi_{xx}|$ and $|\Phi_{xy}|$ with the distance to the reference bond.
Red and blue bonds denote opposite relative signs. Bond width scales linearly
with $\log_{10}|\Phi|$ for $10^{-7}\leq|\Phi|\leq10^{0}$ and is clipped to
the endpoint widths outside this range. The DMRG pairing correlations shown are extrapolated to zero truncation results.
In this study, we focus on comparing the pairing correlations
of the $t'$-Hubbard and Emery models, rather than determining
whether these models exhibit long-range superconducting
order~\cite{xuCoexistenceSuperconductivityPartially2024a,ponsioenSuperconductingStripesHoledoped2023}.

\begin{figure}[!htbp]
\centering
\includegraphics[width=\columnwidth]{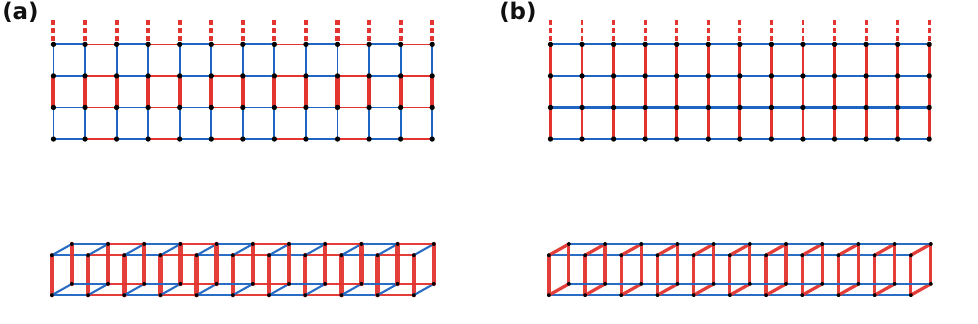}
\caption{Different possible pairing symmetries on width-four cylinders. Panels (a) and (b) show the plaquette $d$-wave and $d_{x^2-y^2}$ pairing symmetries, respectively. In each panel, the upper diagram gives the planar sign convention and the lower diagram the corresponding cylinder geometry. Red and blue bonds denote opposite signs of the pairing correlation relative to the same reference bond.}
\label{fig:pairing-schematic}
\end{figure}

In a previous study of the $t'$-Hubbard model, a special plaquette $d$-wave pairing symmetry was observed on four-leg cylinders~\cite{chungPlaquetteOrdinaryDwave2020}. In Fig.~\ref{fig:pairing-schematic}, we give an illustration of the plaquette $d$-wave pairing symmetry and the ordinary $d$-wave pairing symmetry for cuprates.

\subsubsection{Pairing correlations on four-leg cylinders}
\begin{figure*}[!tp]
\centering
\includegraphics[width=\textwidth,height=0.80\textheight,keepaspectratio]{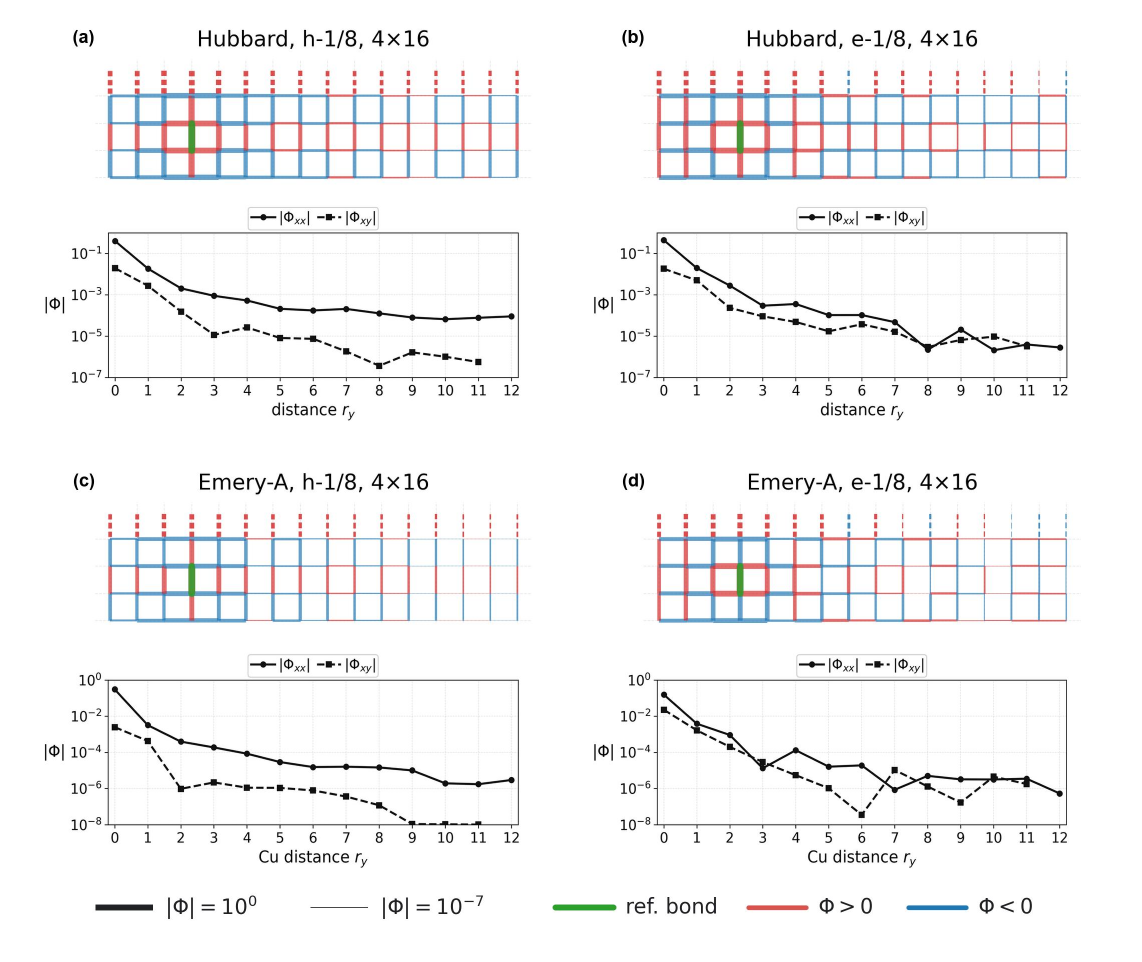}
\caption{Results for pairing correlations on $4\times16$ cylinders. Panels (a,b) show the results for the $t'$-Hubbard model at $1/8$ hole and $1/8$ electron dopings, respectively; panels (c,d) show the corresponding Emery model results with parameter set A. The upper plots map signed $\Phi_{\alpha\beta}$ in real space relative to the green $x$-oriented bond. Bond width scales linearly with $\log_{10}|\Phi|$ for $10^{-7}\leq|\Phi|\leq10^{0}$ and is clipped to the endpoint widths outside this range. The lower plots show the magnitudes $|\Phi_{xx}|$ and $|\Phi_{xy}|$. The upper dashed $x$ bonds denote the periodic boundary connections. Both models exhibit plaquette $d$-wave symmetry at $1/8$ hole doping, where $|\Phi_{xx}|$ is much larger than $|\Phi_{xy}|$ at the same distance. For both models at $1/8$ electron doping, no clear pairing symmetry can be identified. But the sign pattern is similar between the $t'$-Hubbard and the Emery model with parameter set A.}
\label{fig:pair-416-config-line-refx-4x2}
\end{figure*}

At $1/8$ hole doping on the $4\times16$ cylinders, the $t'$-Hubbard and
Emery-A correlations in Fig.~\ref{fig:pair-416-config-line-refx-4x2}(a,c) exhibit
the same relative signs between $\Phi_{xx}$ and $\Phi_{xy}$. $\Phi_{xx}$ display alternative signs along the periodic direction. 
In both models, $|\Phi_{xx}|$ is much larger than $|\Phi_{xy}|$.
These results are consistent with the plaquette $d$-wave pairing symmetry~\cite{chungPlaquetteOrdinaryDwave2020} in
Fig.~\ref{fig:pairing-schematic}(a) rather than the ordinary $d$-wave pattern.
Thus, the plaquette $d$-wave pairing symmetry previously reported in the single-band model~\cite{chungPlaquetteOrdinaryDwave2020} is also observed in the Emery
model. From Fig.~\ref{fig:mn-416-config-profile-composite}, we know both models show half-filled stripes in their spin and charge correlations.

A previous study~\cite{whiteDopingAsymmetryStriping2015a}
reported an ordinary $d$-wave-like pairing structure for the Emery model with
the same parameter set A. In this study~\cite{whiteDopingAsymmetryStriping2015a}, uniform singlet pairing fields were applied
to longitudinal nearest-neighbor Cu--Cu bonds in the edge of a width-four
cylinder, which is incompatible to the plaquette $d$-wave pairing symmetry. This can explain the
difference between our results and the results in~\cite{whiteDopingAsymmetryStriping2015a}. 

At $1/8$ electron doping, the pairing correlations shown in Fig.~\ref{fig:pair-416-config-line-refx-4x2}(b,d) do not reveal a clear pairing symmetry in either model. However, the sign pattern is similar between the $t'$-Hubbard and the Emery model
with parameter set A. More pairing correlation results are provided in Fig.~S22 in the Supplementary Materials.

The consistency of the pairing symmetry, together with the agreement of spin and charge density patterns discussed in the previous section, indicates that the $t'$-Hubbard model and the Emery model host similar low-energy physics on the width-4 cylinders. 

\subsubsection{Pairing correlations on six-leg cylinders}
\begin{figure*}[!tp]
\centering
\includegraphics[width=\textwidth,height=0.80\textheight,keepaspectratio]{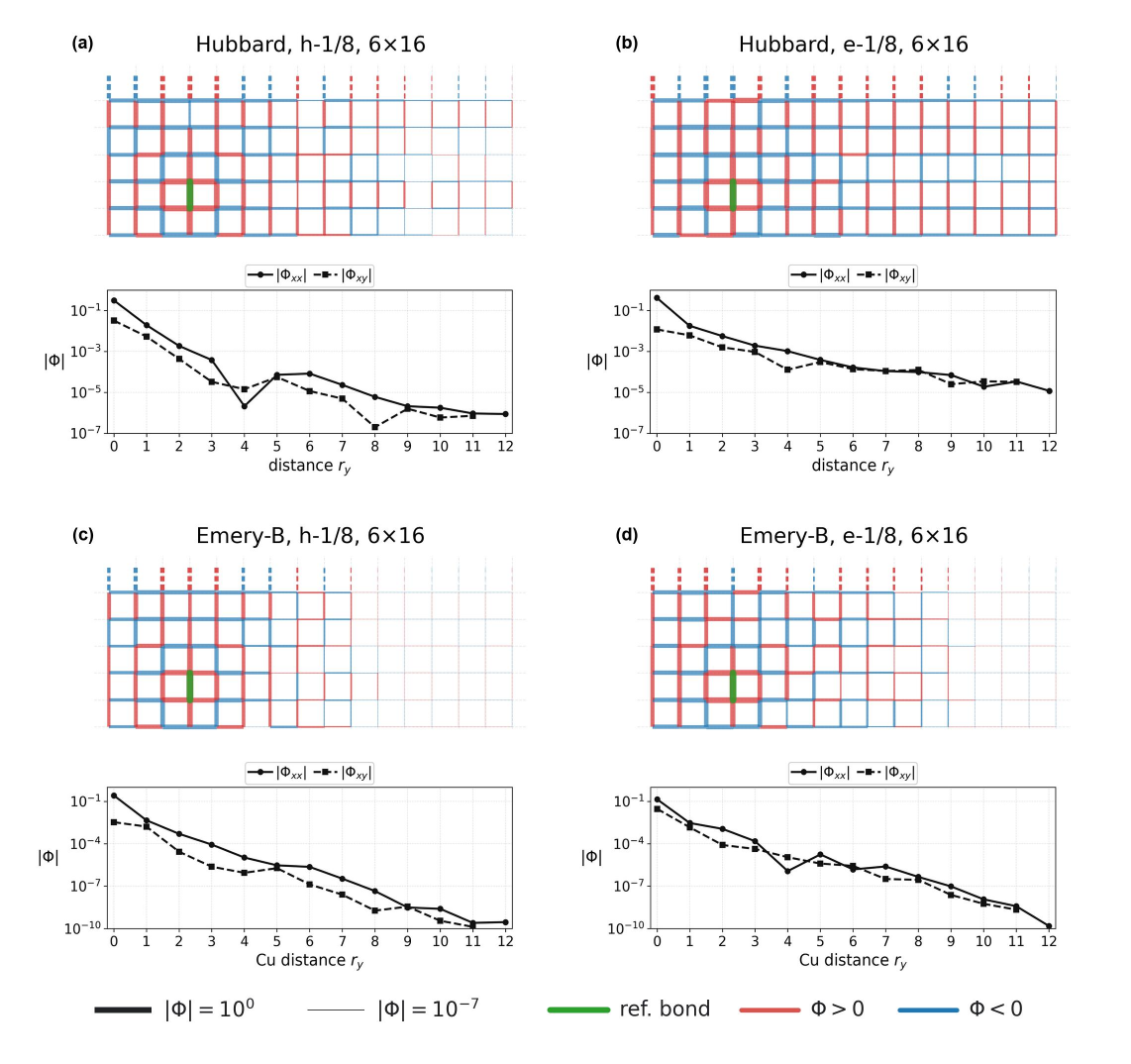}
\caption{Same as in Fig.~\ref{fig:pair-416-config-line-refx-4x2} but for $6 \times 16$ systems. For both the $t'$-Hubbard model and the Emery model with parameter set B, we can't identify a clear pairing symmetry from the pairing correlations at both $1/8$ electron and $1/8$ hole dopings. But there is no clear difference between $|\Phi_{xx}|$ and $|\Phi_{xy}|$ at the same distance. See the main text for further discussion.}
\label{fig:pair-616-config-line-refx-4x2}
\end{figure*}

At $1/8$ hole doping on the $6\times16$ cylinders, the pair-pair correlations for $t'$-Hubbard and
Emery-B correlations in Fig.~\ref{fig:pair-616-config-line-refx-4x2}(a, c) show d-wave like structure in Fig.~\ref{fig:pairing-schematic}(b) but
with many defects. The pair-pair correlations shown in Fig.~\ref{fig:pair-616-config-line-refx-4x2}(b,d) exhibit similar pattern at $1/8$ electron doping. The relative strength of $|\Phi_{xx}|$ and $|\Phi_{xy}|$ are comparable at same distance, different from the plaquette $d$-wave pairing in the $1/8$ hole doping case on width-4 cylinders. These results are consistent with results in~\cite{chungPlaquetteOrdinaryDwave2020}. More pairing results are provided in Fig.~S23 in the Supplementary Materials. 

We don't attempt to determine whether long-range pairing is present in the $t'$-Hubbard model and the Emery model here in this work. It is known that the pairing correlations have very large finite size effect \cite{xuCoexistenceSuperconductivityPartially2024a} as also demonstrated by the change of pairing symmetry from width-4 to width-6 cylinders in early discussions.

\begin{figure}[!htbp]
\centering
\includegraphics[width=\columnwidth]{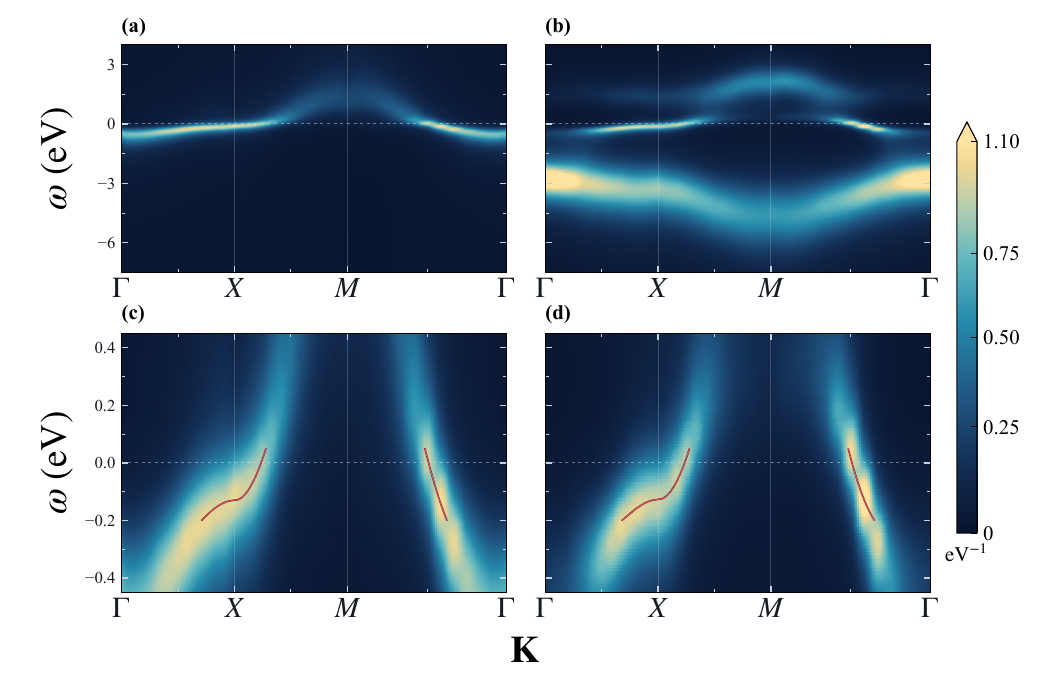}
\caption{Single-particle excitation spectra in the electron representation
at $1/8$ hole doping, computed on $96$-unit-cell periodic clusters
($24\times 4$, $4\times 24$, and tilted geometries; see Sec.~II\,F).
Panels (a) and (b) show the spectra of the one-band
$t'$-Hubbard and three-band Emery models, respectively. The frequency
$\omega$ is expressed in eV using $t=0.354\,\mathrm{eV}$ for the Hubbard
model and $t_{pd}=1.10\,\mathrm{eV}$ for the Emery model.
Panels (c) and (d) show the spectra near the Fermi level ($\omega=0$),
where the two models exhibit similar low-energy dispersions.
Solid red curves show the tight-binding fits.}
\label{spectra}
\end{figure}

\subsection{Single particle spectrum}
To complement the ground-state comparisons of spin, charge, and pairing correlations, we further examine the finite-temperature single-particle excitation spectra $A_e(\mathbf{k}, \omega)$ in the electron representation at $1/8$ hole doping using DQMC combined with stochastic analytic continuation (Sec.~II\,F). Fig.~\ref{spectra} compares the spectra of the one-band $t'$-Hubbard model ($\beta t = 3.0$) and the three-band Emery model with parameter set~B ($\beta t_{pd} = 7.0$) along the high-symmetry path $\Gamma \to X \to M \to \Gamma$, where the energy scale is converted to $\mathrm{eV}$ using $t = 0.354~\mathrm{eV}$ and $t_{pd} = 1.10~\mathrm{eV}$, respectively~\cite{Seibold2005PRL,Devereaux2025PRB}.

Over the broad energy range shown in Fig.~\ref{spectra}(a) and Fig.~\ref{spectra}(b), both models exhibit high-energy spectral weight above the Fermi level ($\omega \approx 1.5\text{--}3~\mathrm{eV}$) associated with the upper Hubbard band, while the Emery model displays a more pronounced Hubbard gap separating the low-energy states from the upper Hubbard band. Below the Fermi level, the two models show expected differences at deeper binding energies stemming from their distinct orbital contents: in the $t'$-Hubbard model [Fig.~\ref{spectra}(a)], the occupied weight originates solely from the lower Hubbard band down to approximately $-3.5~\mathrm{eV}$; in contrast, in the three-band Emery model [Fig.~\ref{spectra}(b)], in addition to the Zhang--Rice singlet (ZRS) band near $\omega = 0$, substantial spectral weight appears between roughly $-1.5$ and $-5.5~\mathrm{eV}$, arising from the explicit oxygen $p$ bands and lower Cu--O hybridized states that are integrated out in the effective one-band description.

Despite these high-energy orbital differences, the low-energy excitations near the Fermi level ($\omega \in [-0.4, 0.4]~\mathrm{eV}$), shown in Fig.~\ref{spectra}(c) and Fig.~\ref{spectra}(d), are remarkably consistent between the two models. In both the single $t'$-Hubbard model [Fig.~\ref{spectra}(c)] and  the Emery model [Fig.~\ref{spectra}(d)], the dominant quasiparticle-like feature disperses upward from roughly $-0.3~\mathrm{eV}$ at $\Gamma$ toward a flat saddle-point region located slightly below $\omega = 0$ near $X$, continues above the Fermi level toward $M$, and crosses $\omega = 0$ along the nodal $M \to \Gamma$ direction. As illustrated by the solid red tight-binding fits in Fig.~\ref{spectra}(c) and Fig.~\ref{spectra}(d), the two models share nearly identical low-energy bandwidths, dispersion shapes, and Fermi-level crossings once mapped onto physical energy units. These spectroscopic results provide further evidence that the low-energy physics of the three-band Emery model is faithfully captured by the one-band $t'$-Hubbard model.

\section{Conclusion and perspectives}
\label{sec:conclusion}
We perform a comprehensive comparative study of the one-band $t'$-Hubbard and three-band Emery models with parameters corresponding to cuprates. In the ground state study on narrow cylinders, we find both models form partially filled stripes
in the hole-doped regime. On the electron-doped side, both models display N\'eel antiferromagnetic correlations. These results are consistent with the typical experimental phase diagram of cuprates. The pairing correlations for the two models also agree qualitatively. The plaquette $d$-wave pairing symmetry previously reported
in the hole-doped $t'$-Hubbard model~\cite{chungPlaquetteOrdinaryDwave2020} on width-four cylinders is also observed in the Emery model. Furthermore, finite-temperature Determinant Quantum Monte Carlo calculations of the single-particle spectra at $1/8$ hole doping reveal closely matching low-energy dispersions near the Fermi level in both models, despite high-energy differences associated with deep-lying oxygen bands in the Emery model. Though our study is restricted to relative small finite systems, these results support the conclusion that the one-band $t'$-Hubbard model and the three-band Emery model host similar low-energy physics. 

\begin{acknowledgments}
We acknowledge support from the National Natural Science Foundation of China
(Grant Nos.~12522406, 12274290, 12494594, 12504180, 12621008, 12641401,  12347107 and  12474146), and the National Key Research and
Development Program of the Ministry of Science and Technology of China
(Grant No.~2022YFA1405400). SSH and ZXL acknowledge Beijing Natural Science Foundation under Grant No. JR25007. HKJ acknowledges the support from the start-up funding from ShanghaiTech University.
\end{acknowledgments}

\clearpage
\bibliography{main_refs}

\end{document}


\title{Supplemental Materials for ``A comparative study of the three-band Emery and one-band Hubbard models for cuprates''}

\author{Ping Xu}
\thanks{These authors contributed equally.}
\affiliation{Key Laboratory of Artificial Structures and Quantum Control (Ministry of Education),  School of Physics and Astronomy, Shanghai Jiao Tong University, Shanghai 200240, China}

\author{Xiaodong Wang}
\thanks{These authors contributed equally.}
\affiliation{Beijing National Laboratory for Condensed Matter Physics and Institute of Physics, Chinese Academy of Sciences, Beijing 100190, China}
\affiliation{School of Physical Sciences, University of Chinese Academy of Sciences, Beijing 100190, China}

\author{Shao-Hang Shi}
\thanks{These authors contributed equally.}
\affiliation{Beijing National Laboratory for Condensed Matter Physics and Institute of Physics, Chinese Academy of Sciences, Beijing 100190, China}
\affiliation{School of Physical Sciences, University of Chinese Academy of Sciences, Beijing 100190, China}

\author{Hui-Ke Jin}
\email{jinhk@shanghaitech.edu.cn}
\affiliation{School of Physical Science and Technology, ShanghaiTech University, Shanghai 201210, China}

\author{Kun Jiang}
\email{jiangkun@iphy.ac.cn}
\affiliation{Beijing National Laboratory for Condensed Matter Physics and Institute of Physics, Chinese Academy of Sciences, Beijing 100190, China}
\affiliation{School of Physical Sciences, University of Chinese Academy of Sciences, Beijing 100190, China}

\author{Zi-Xiang Li}
\email{zixiangli@iphy.ac.cn}
\affiliation{Beijing National Laboratory for Condensed Matter Physics and Institute of Physics, Chinese Academy of Sciences, Beijing 100190, China}
\affiliation{School of Physical Sciences, University of Chinese Academy of Sciences, Beijing 100190, China}

\author{Mingpu Qin}
\email{qinmingpu@sjtu.edu.cn}
\affiliation{Key Laboratory of Artificial Structures and Quantum Control (Ministry of Education),  School of Physics and Astronomy, Shanghai Jiao Tong University, Shanghai 200240, China}
\affiliation{Hefei National Laboratory, Hefei 230088, China}

\date{\today}
\maketitle

\onecolumngrid
\renewcommand{\thefigure}{S\arabic{figure}}
\renewcommand{\thetable}{S\arabic{table}}
\renewcommand{\thesection}{S\arabic{section}}

\section{Spin and charge densities and competing stripe states}

This section supplements the main-text spin and charge results with the
width-four doping evolution and comparisons of competing stripe states on
six-leg cylinders. The Hubbard parameters are $t=1$, $t'=-0.2$, and $U=8$;
the Emery parameter sets A, B, and C are defined in Table~I of the main text.

The display conventions follow the main text. Arrow length for spin density scales as
$|m_z|^{5/4}$, and density-marker area as $(|q|/q_{\rm ref})^p$, where
$q=n_{h,i}$ for Hubbard and $q=\delta n^a_{h,i}$ for Emery.
The marker-area scaling exponent is $p=2.8$ with $q_{\rm ref}=0.20$ for
Hubbard and Cu, and $p=1.4$ with $q_{\rm ref}=0.10$ for O.
Brown arrows indicate the sign of the staggered spin density; in the Emery
configurations, squares and diamonds denote Cu and O sites, respectively,
and red (blue) density markers denote positive (negative) changes.
The curves are averaged along the periodic direction, with Emery charge
shown as the total hole-density change per CuO$_2$ cell.

\subsection{\texorpdfstring{$4\times24$ cylinders: doping evolution}{4x24 cylinders: doping evolution}}

\begin{figure}[p]
\centering
\includegraphics[width=\textwidth,height=0.86\textheight,keepaspectratio]{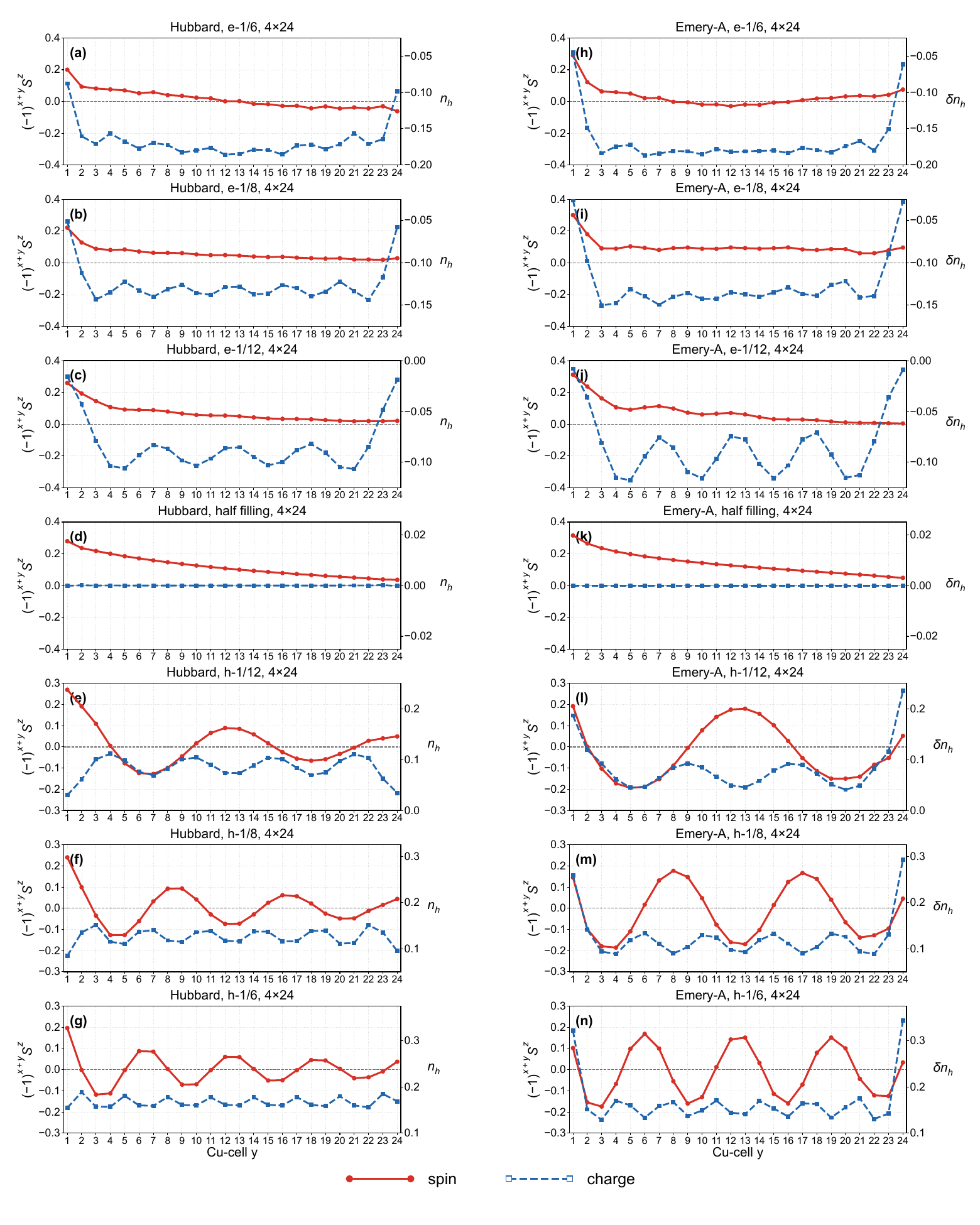}
\caption{Staggered-spin-density and hole-density curves showing the width-four doping evolution. Panels (a)--(g) show the Hubbard model and panels (h)--(n) the Emery-A model, ordered from $1/6$ electron doping through half filling to $1/6$ hole doping. For both models, the DMRG results are shown as solid red lines with circles for the staggered spin density and dashed blue lines with squares for the hole density. The selected hole-doped states show half-filled stripes; the electron-doped states remain antiferromagnetic with charge modulations.}
\label{fig:sm-width4-doping-overview}
\end{figure}

Figure~\ref{fig:sm-width4-doping-overview} compares the staggered-spin-density
and hole-density curves of the Hubbard and Emery-A models from electron to
hole doping, including half filling, using $D$ up to $18000$.
It supplements the width-four comparison in the main text with the doping
evolution of the magnetic and stripe patterns.

\clearpage
\subsection{\texorpdfstring{$6\times16$ cylinders: competing stripe states}{6x16 cylinders: competing stripe states}}

Figures~S2, S4, and S6 compare the energies of the $1/2$- and $2/3$-filled stripe candidates for $6\times16$ Emery-A, Emery-B, and Emery-C at $1/8$ hole doping, respectively. Figures~S3, S5, and S7 show their corresponding spin and hole density results.
For set A, the fitted energy curves cross at finite truncation error,
suggesting competition between the two stripe states. For sets B and C,
the finite-truncation-error energies and zero-truncation-error
extrapolations favor the $2/3$ stripe.
In all six energy comparisons (Figs.~S2, S4, S6, S8, S10, and S12), circles show finite-$D$ energies, solid lines show linear fits, and stars mark the zero-truncation-error intercepts. The legends give the extrapolated energies per site.

\begin{figure}[!htbp]
\centering
\includegraphics[width=\textwidth,height=0.42\textheight,keepaspectratio]{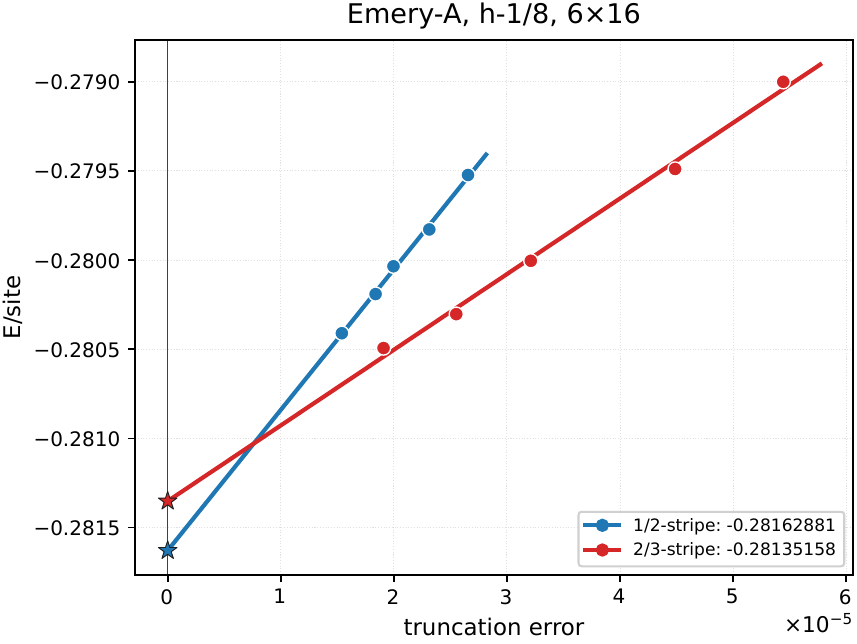}

\caption{Energy comparison and linear extrapolations to zero truncation error limit for the $1/2$- and $2/3$-filled stripe states of the $6\times16$ Emery-A model at $1/8$ hole doping. The fitted energy curves cross at finite truncation error, reversing the relative energy ordering upon extrapolation to zero truncation error limit and suggesting competition between the two stripe states.}
\label{fig:sm-616_a-energy}
\end{figure}

\begin{figure}[!htbp]
\centering
\includegraphics[width=\textwidth,height=0.82\textheight,keepaspectratio]{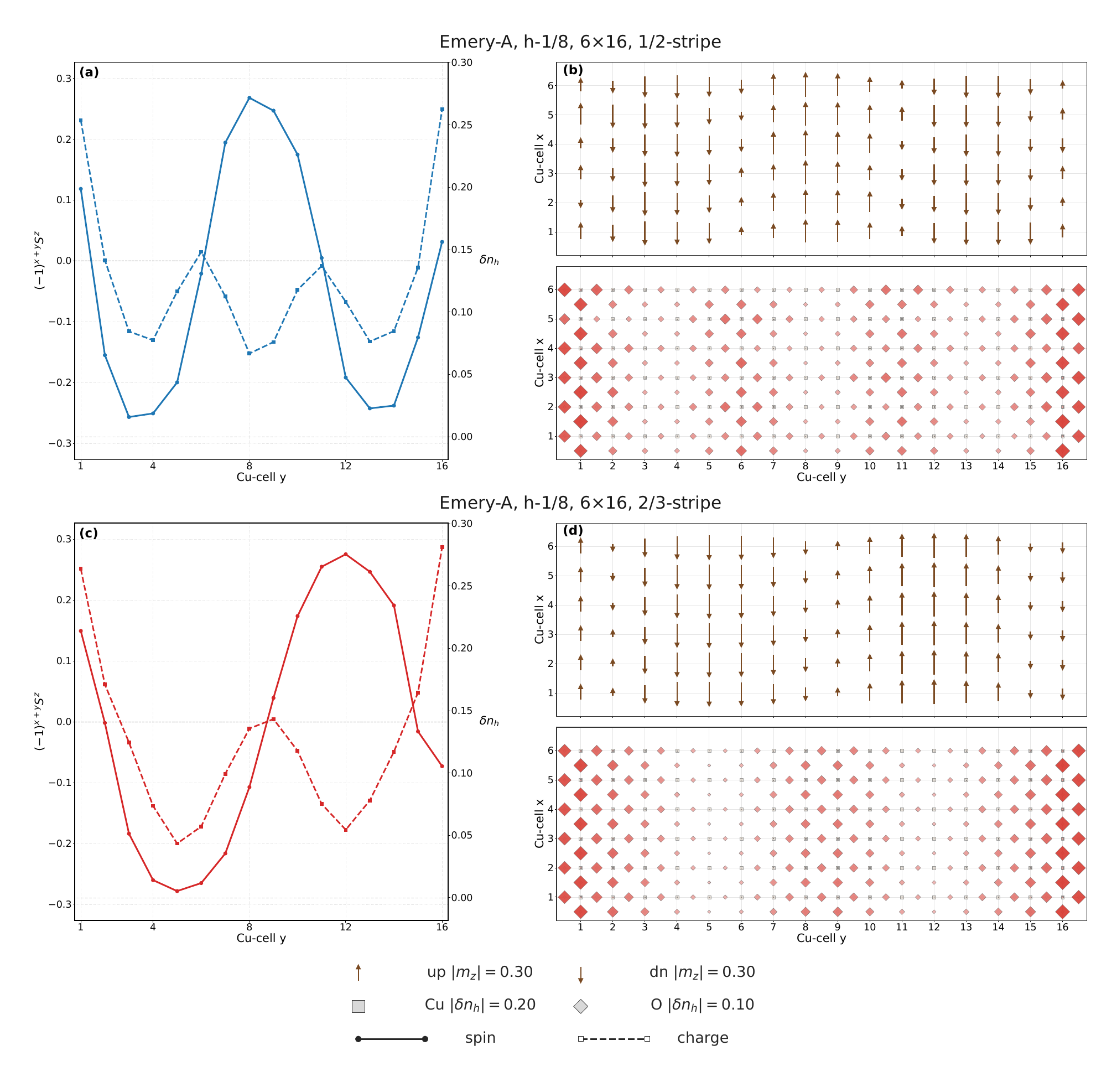}

\caption{Staggered-spin-density and hole-density curves and configurations of the $6\times16$ Emery-A stripe candidates at $1/8$ hole doping. The upper row shows the $1/2$ stripe and the lower row the $2/3$ stripe; the left panels show extrapolated staggered-spin-density and hole-density curves and the right panels show the corresponding staggered-spin-density and hole-density configurations. Red and blue density markers denote positive and negative values, respectively.}
\label{fig:sm-616_a-density-config}
\end{figure}
\clearpage

\begin{figure}[!htbp]
\centering
\includegraphics[width=\textwidth,height=0.42\textheight,keepaspectratio]{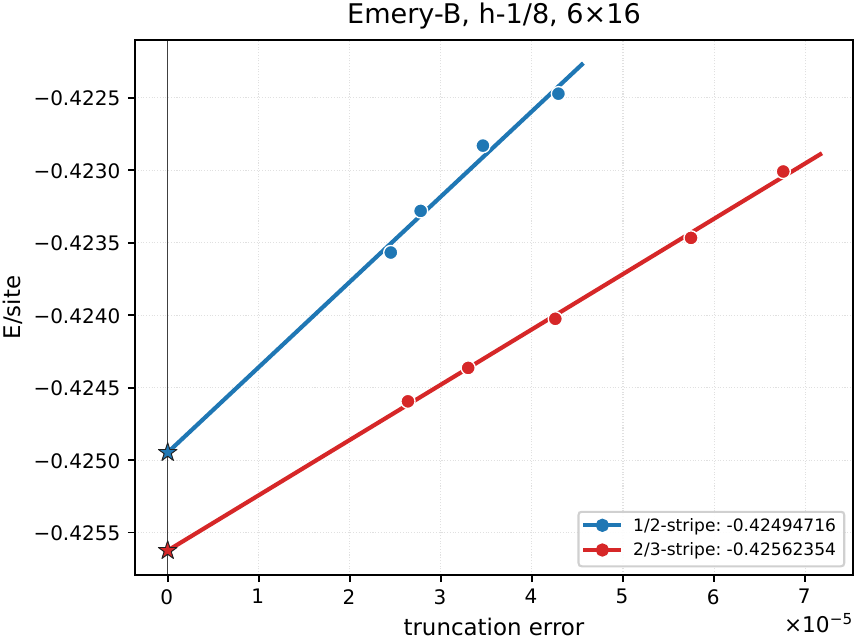}

\caption{Energy comparison and linear extrapolations to zero truncation error limit for the $1/2$- and $2/3$-filled stripe states of the $6\times16$ Emery-B model at $1/8$ hole doping. The finite-truncation-error energies and zero-truncation-error extrapolations favor the $2/3$-filled stripe.}
\label{fig:sm-616_b-energy}
\end{figure}

\begin{figure}[!htbp]
\centering
\includegraphics[width=\textwidth,height=0.82\textheight,keepaspectratio]{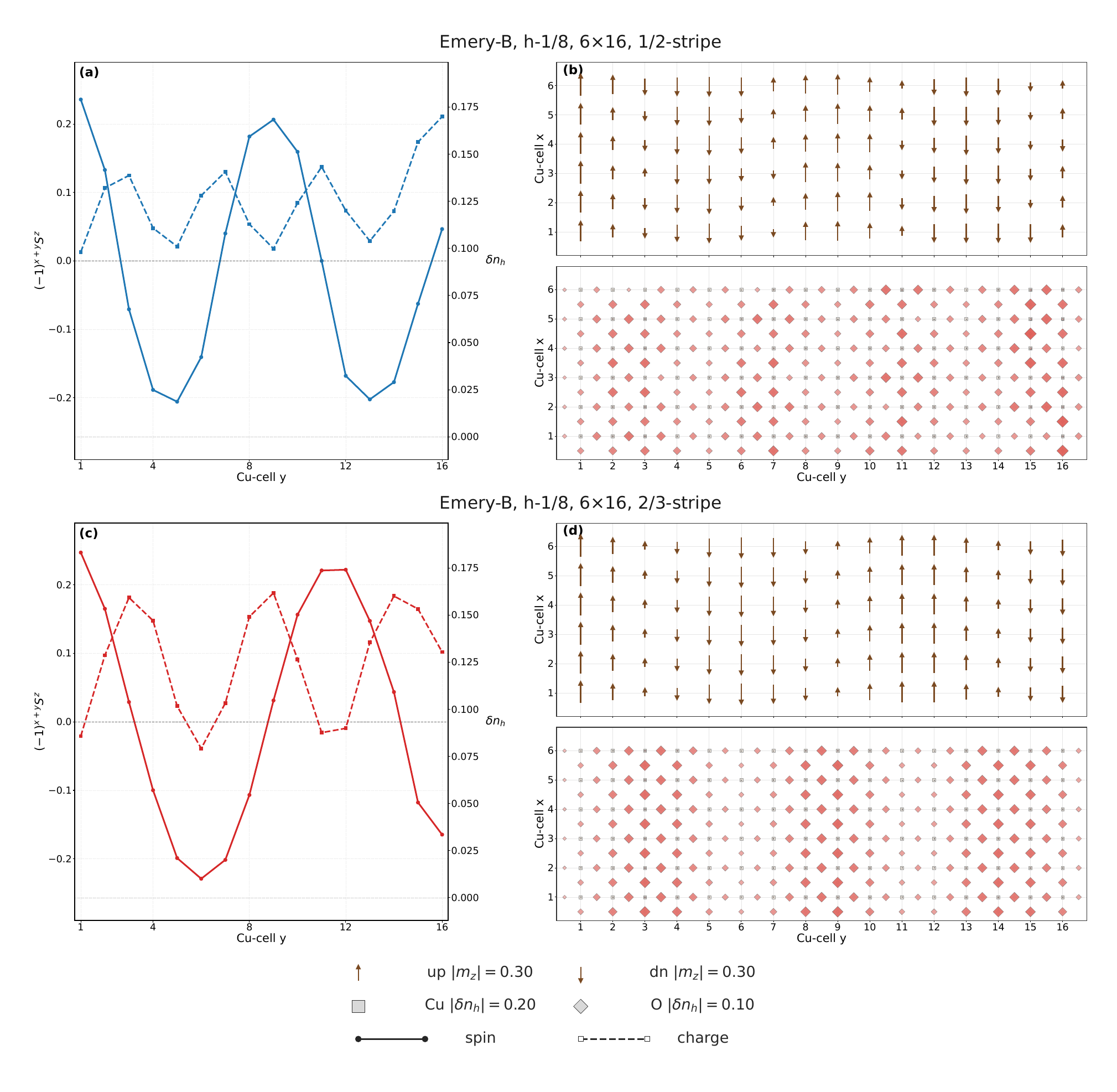}

\caption{Staggered-spin-density and hole-density curves and configurations of the $6\times16$ Emery-B stripe candidates at $1/8$ hole doping. The upper row shows the $1/2$ stripe and the lower row the $2/3$ stripe; the left panels show extrapolated staggered-spin-density and hole-density curves and the right panels show the corresponding staggered-spin-density and hole-density configurations. Red and blue density markers denote positive and negative values, respectively.}
\label{fig:sm-616_b-density-config}
\end{figure}
\clearpage

\begin{figure}[!htbp]
\centering
\includegraphics[width=\textwidth,height=0.42\textheight,keepaspectratio]{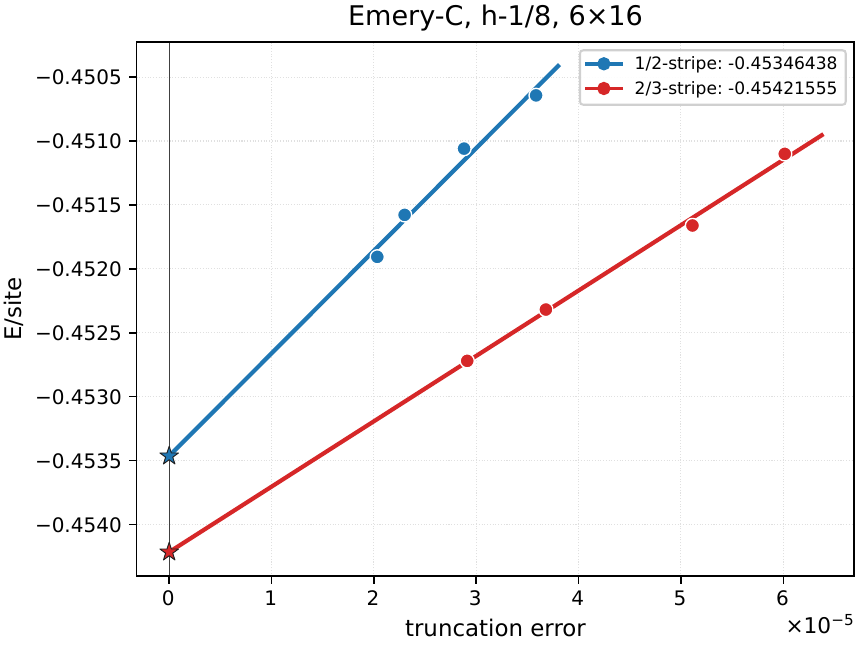}

\caption{Energy comparison and linear extrapolations to zero truncation error limit for the $1/2$- and $2/3$-filled stripe states of the $6\times16$ Emery-C model at $1/8$ hole doping. The finite-truncation-error energies and zero-truncation-error extrapolations favor the $2/3$-filled stripe.}
\label{fig:sm-616_c-energy}
\end{figure}

\begin{figure}[!htbp]
\centering
\includegraphics[width=\textwidth,height=0.82\textheight,keepaspectratio]{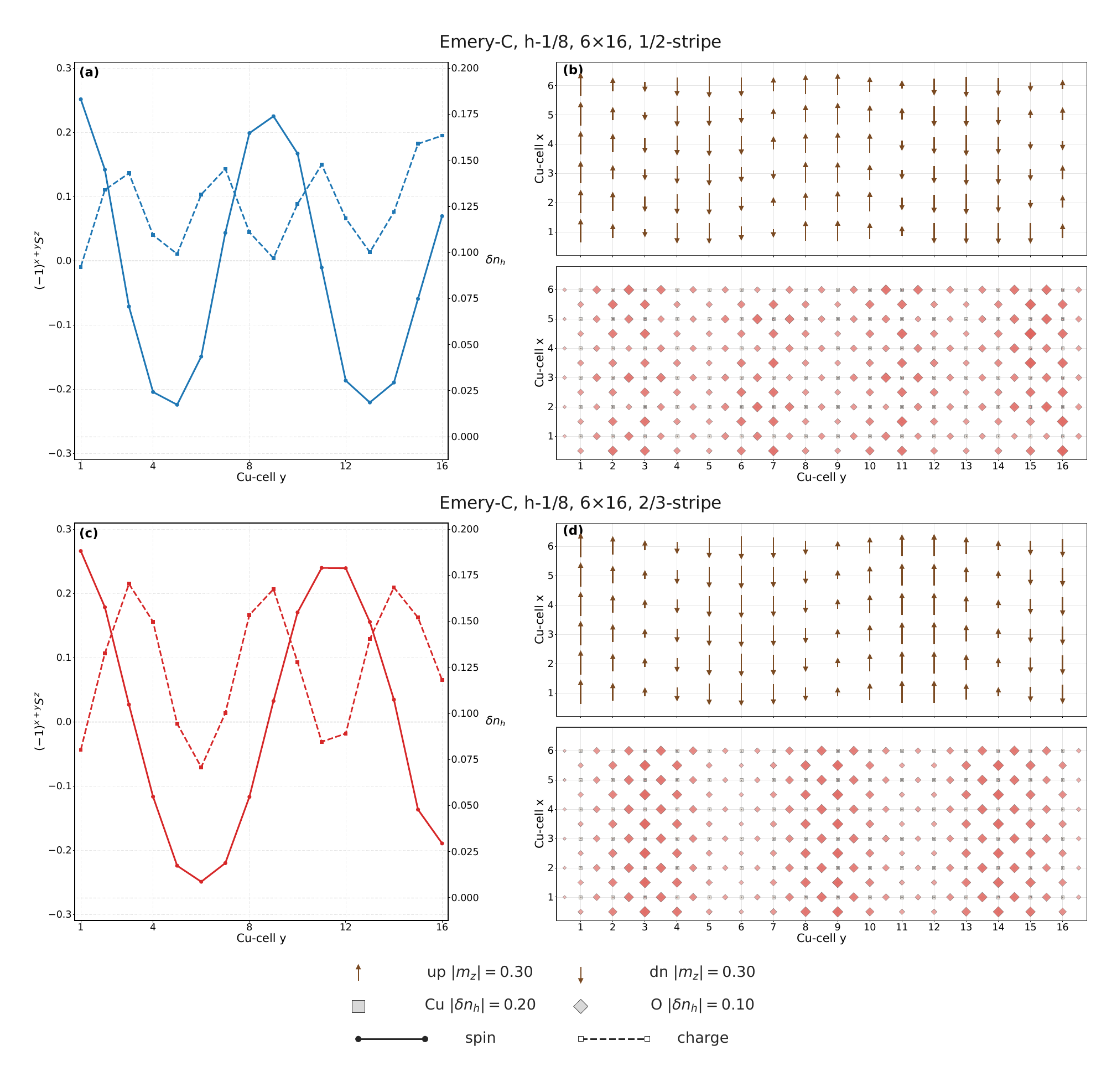}

\caption{Staggered-spin-density and hole-density curves and configurations of the $6\times16$ Emery-C stripe candidates at $1/8$ hole doping. The upper row shows the $1/2$ stripe and the lower row the $2/3$ stripe; the left panels show extrapolated staggered-spin-density and hole-density curves and the right panels show the corresponding staggered-spin-density and hole-density configurations. Red and blue density markers denote positive and negative values, respectively.}
\label{fig:sm-616_c-density-config}
\end{figure}
\clearpage

\subsection{\texorpdfstring{$6\times24$ cylinders: stripe competition and commensurability}{6x24 cylinders: stripe competition and commensurability}}
\label{sec:sm-long-six-leg}

At $1/8$ hole doping on $6\times24$ cylinders, the Emery-B $3/5$- and $3/4$-filled stripes compete closely: the fitted energy curves cross at finite truncation error, reversing their ordering upon extrapolation to zero truncation error limit (Fig.~S10). Figure~S11 shows these density configurations together with a $1/2$-filled candidate. Analogous crossings occur for Emery-A ($1/2$ and $3/5$, Fig.~S8) and Emery-C ($3/4$ and $3/5$, Fig.~S12); their density configurations are shown in Figs.~S9 and S13, respectively.

\begin{figure}[!htbp]
\centering
\includegraphics[width=\textwidth,height=0.42\textheight,keepaspectratio]{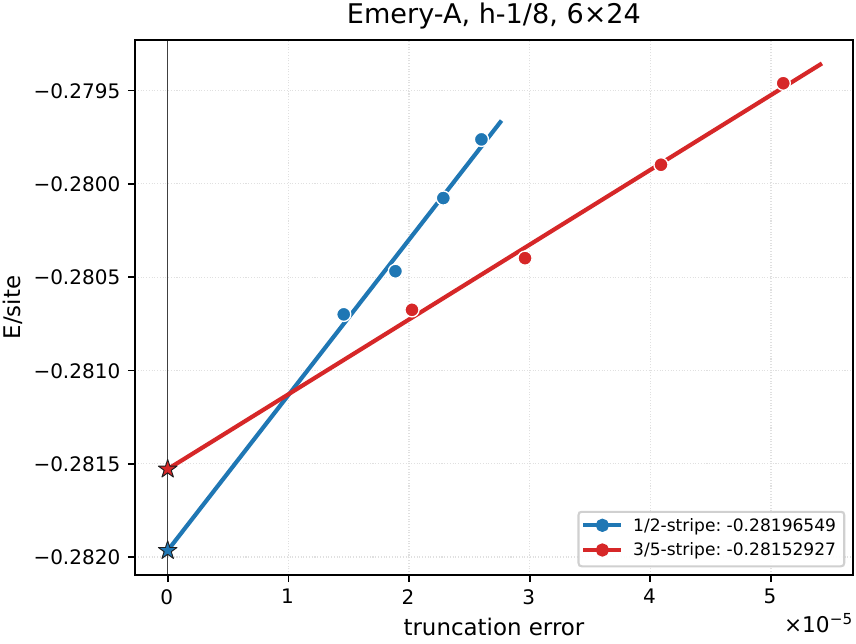}

\caption{Energy comparison and linear extrapolations to zero truncation error limit for the $1/2$- and $3/5$-filled stripe states of the $6\times24$ Emery-A model at $1/8$ hole doping. The fitted energy curves cross at finite truncation error, reversing the relative energy ordering upon extrapolation to zero truncation error limit and suggesting competition between the two stripe states.}
\label{fig:sm-624_a-energy}
\end{figure}

\begin{figure}[!htbp]
\centering
\includegraphics[width=\textwidth,height=0.82\textheight,keepaspectratio]{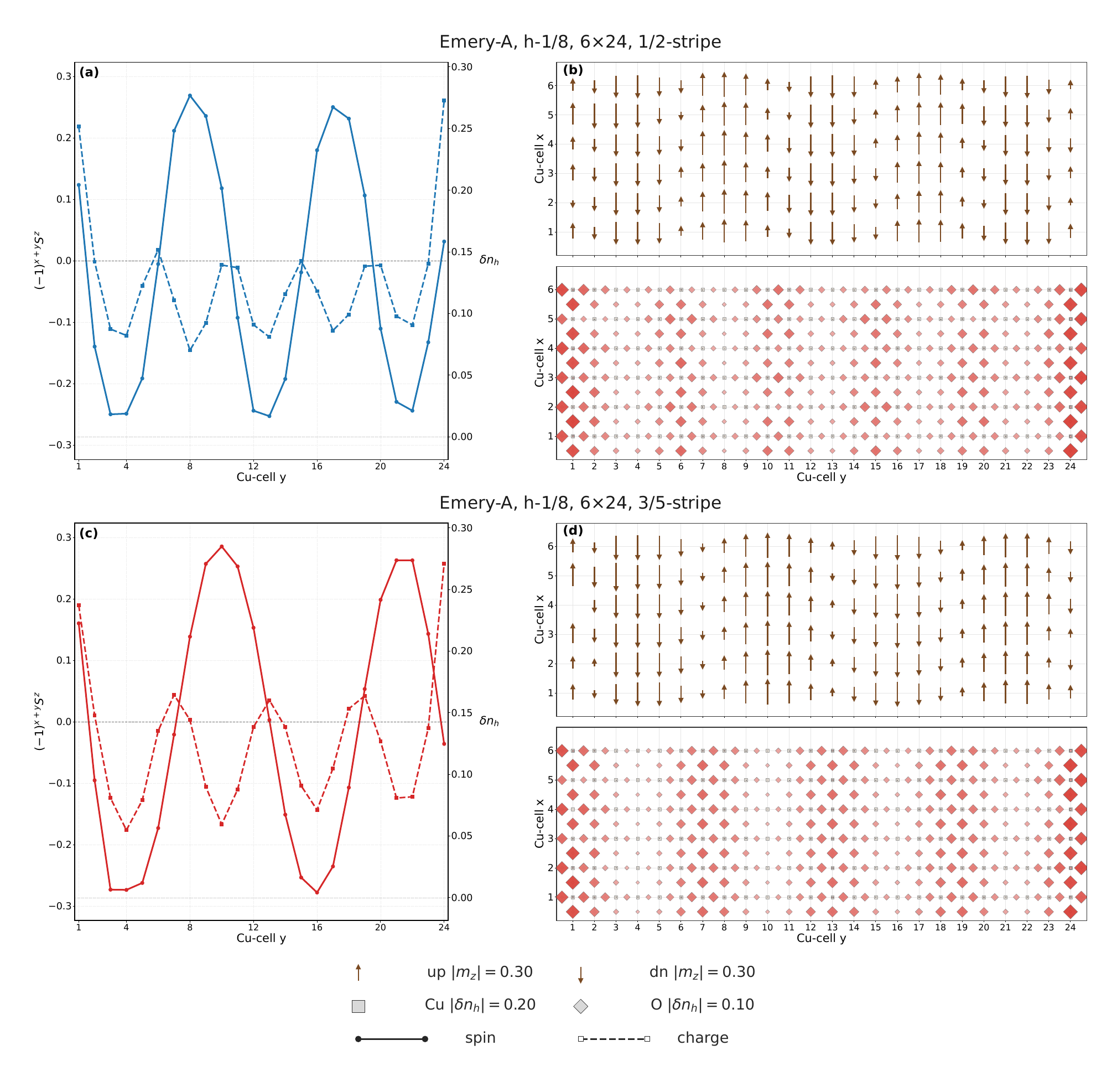}

\caption{Staggered-spin-density and hole-density curves and configurations of the $6\times24$ Emery-A stripe candidates at $1/8$ hole doping. The upper row shows the $1/2$ stripe and the lower row the $3/5$ stripe; the left panels show extrapolated staggered-spin-density and hole-density curves and the right panels show the corresponding staggered-spin-density and hole-density configurations. Red and blue density markers denote positive and negative values, respectively.}
\label{fig:sm-624_a-density-config}
\end{figure}
\clearpage

\begin{figure}[!htbp]
\centering
\includegraphics[width=\textwidth,height=0.42\textheight,keepaspectratio]{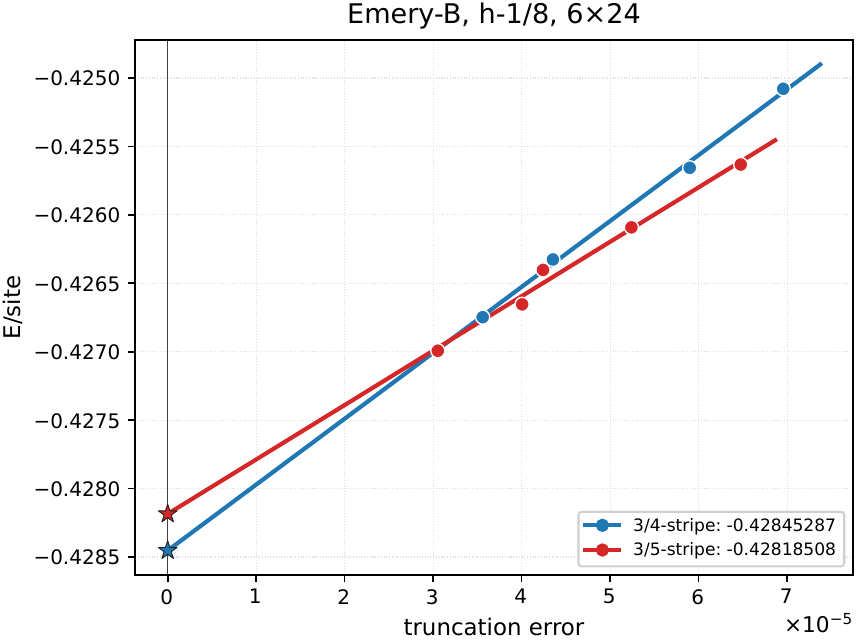}

\caption{Energy comparison and linear extrapolations to zero truncation error limit for the $3/4$- and $3/5$-filled stripe states of the $6\times24$ Emery-B model at $1/8$ hole doping. The fitted energy curves cross at finite truncation error, reversing the relative energy ordering upon extrapolation to zero truncation error limit and suggesting competition between the two stripe states.}
\label{fig:sm-624_b-energy}
\end{figure}

\begin{figure}[!htbp]
\centering
\includegraphics[width=\textwidth,height=0.82\textheight,keepaspectratio]{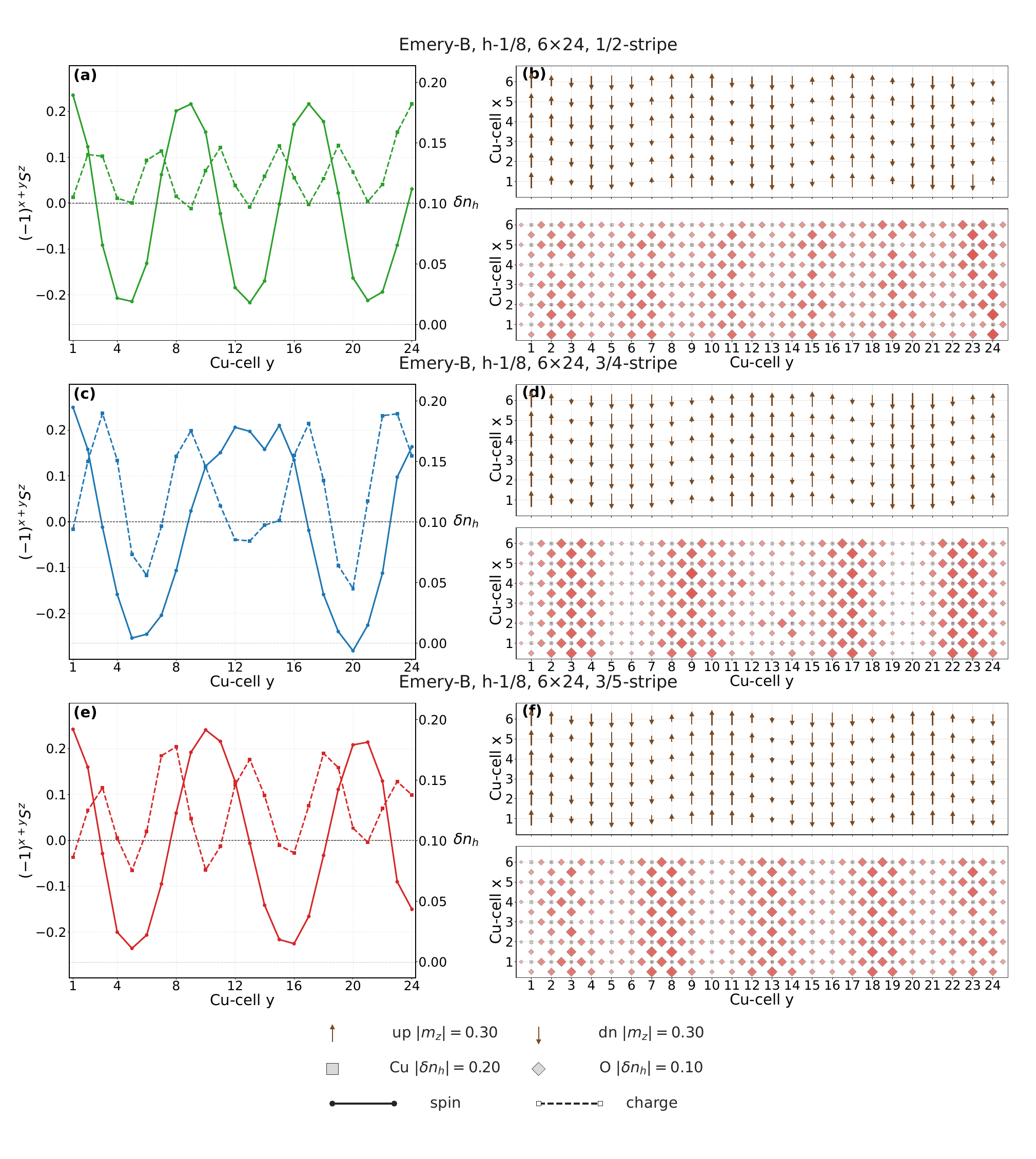}

\caption{Staggered-spin-density and hole-density curves and configurations of the $6\times24$ Emery-B stripe candidates at $1/8$ hole doping. Panels (a,b), (c,d), and (e,f) show the $1/2$, $3/4$, and $3/5$ stripes, respectively; the left panels show extrapolated staggered-spin-density and hole-density curves and the right panels show the corresponding staggered-spin-density and hole-density configurations. Red and blue density markers denote positive and negative values, respectively.}
\label{fig:sm-624_b-density-config}
\end{figure}
\clearpage

\begin{figure}[!htbp]
\centering
\includegraphics[width=\textwidth,height=0.42\textheight,keepaspectratio]{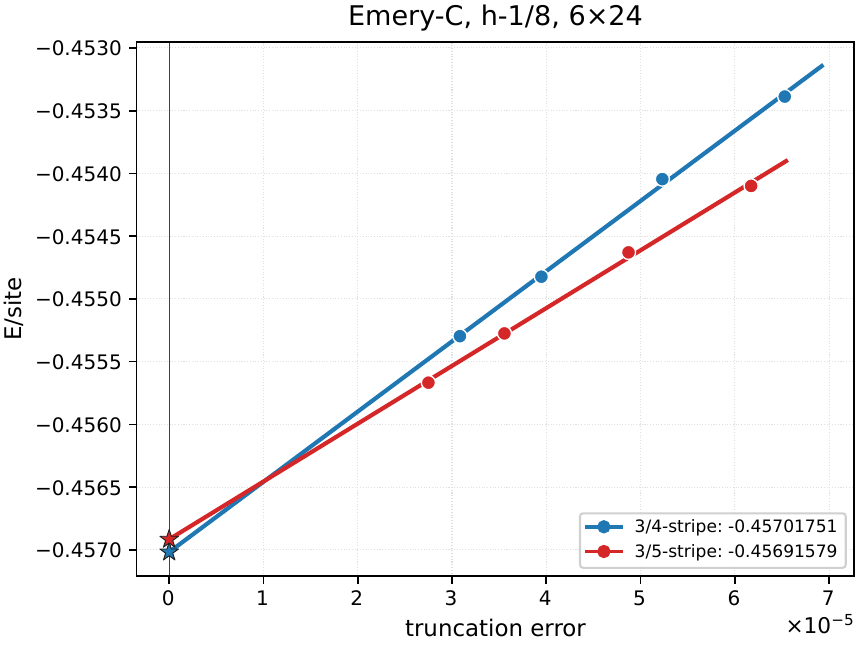}

\caption{Energy comparison and linear extrapolations to zero truncation error limit for the $3/4$- and $3/5$-filled stripe states of the $6\times24$ Emery-C model at $1/8$ hole doping. The fitted energy curves cross at finite truncation error, reversing the relative energy ordering upon extrapolation to zero truncation error limit and suggesting competition between the two stripe states.}
\label{fig:sm-624_c-energy}
\end{figure}

\begin{figure}[!htbp]
\centering
\includegraphics[width=\textwidth,height=0.82\textheight,keepaspectratio]{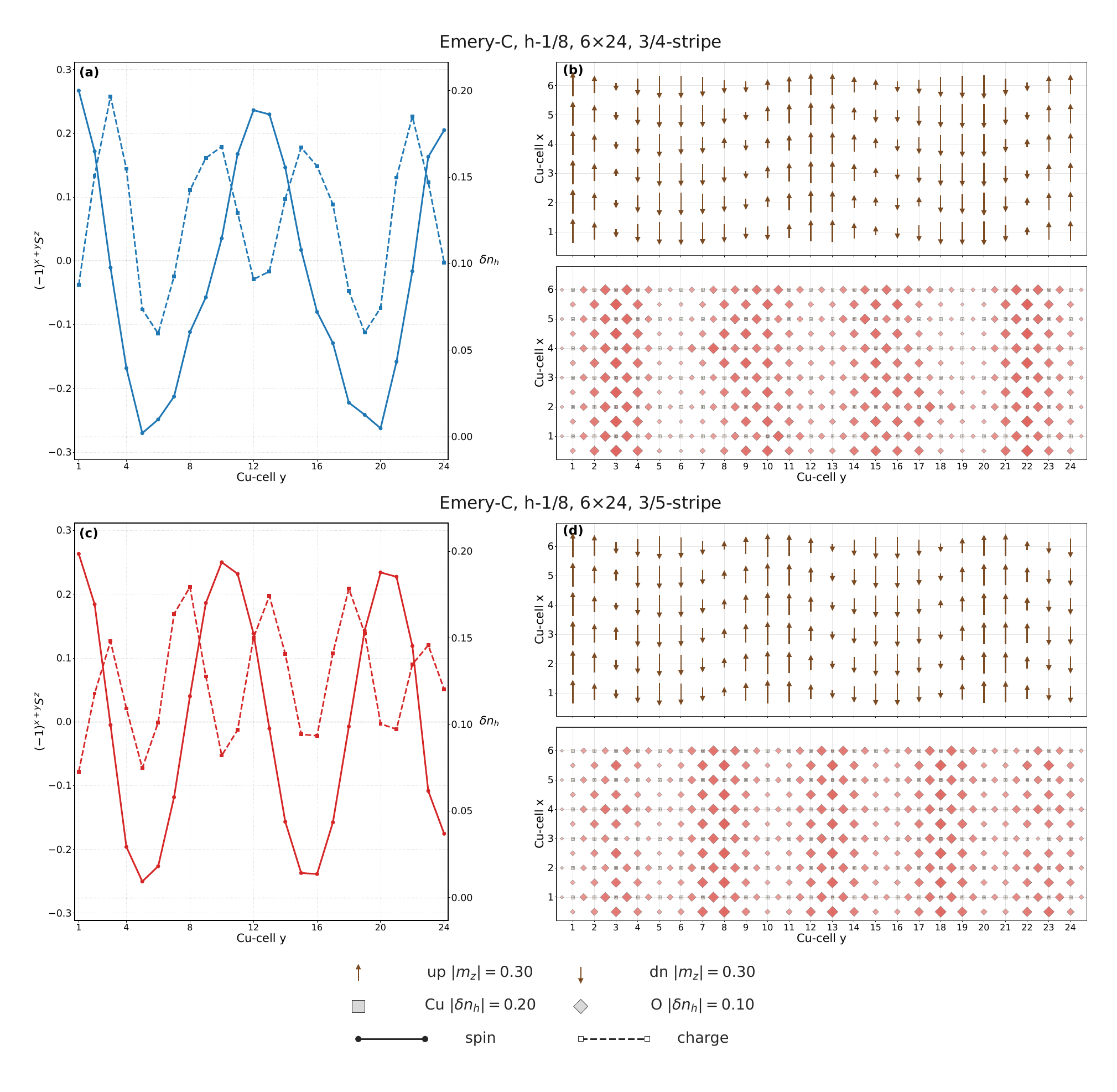}

\caption{Staggered-spin-density and hole-density curves and configurations of the $6\times24$ Emery-C stripe candidates at $1/8$ hole doping. The upper row shows the $3/4$ stripe and the lower row the $3/5$ stripe; the left panels show extrapolated staggered-spin-density and hole-density curves and the right panels show the corresponding staggered-spin-density and hole-density configurations. Red and blue density markers denote positive and negative values, respectively.}
\label{fig:sm-624_c-density-config}
\end{figure}
\clearpage

\begin{figure}[!htbp]
\centering
\includegraphics[width=\textwidth,height=0.66\textheight,keepaspectratio]{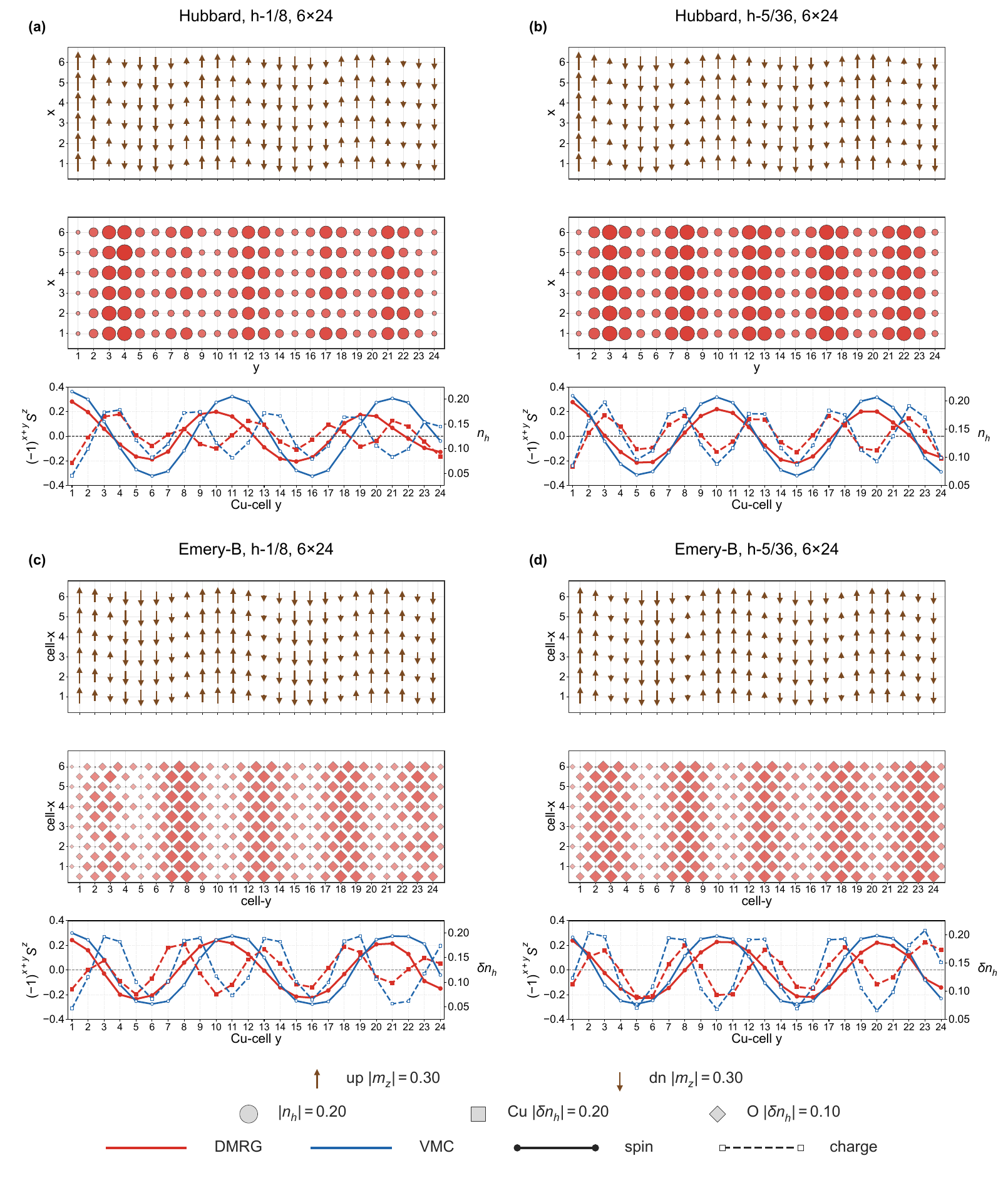}
\caption{Staggered-spin-density and hole-density configurations of the $6\times24$
$t'$-Hubbard (a,b) and Emery-B (c,d) models at $1/8$ (a,c) and $5/36$ (b,d) hole doping.
As in Fig.~2 of the main text, the upper and middle plots show extrapolated
DMRG configurations; the lower plots compare DMRG (red) and VMC (blue)
density curves averaged along the periodic direction.
The $5/36$-doped $2/3$ integer-pair stripes (IPS), with four holes (two pairs)
per stripe, converge better than the selected $1/8$-doped $3/5$ stripes,
suggesting the importance of stripe-filling commensurability.}
\label{fig:sm-long6-density-comparison}
\end{figure}

Figure~\ref{fig:sm-long6-density-comparison} compares the selected
$3/5$-filled stripes at $1/8$ hole doping with the $2/3$-filled stripes at
$5/36$ hole doping in both the Hubbard and Emery-B models.
The latter contain four holes (two pairs) per stripe and are integer-pair
stripes (IPS), whereas the selected $3/5$ states are non-integer-pair
stripes (NIPS). The better convergence of the IPS states, illustrated by the finite-$D$ density and pairing curves in Figs.~S17 and S21, respectively, suggests that stripe-filling commensurability matters on finite cylinders.
Electron doping on $6\times24$ cylinders was not studied because convergence
was already challenging for the $6\times16$ electron-doped systems.

\clearpage

\section{\texorpdfstring{Finite-$D$ spin and charge densities}{Finite-D spin and charge densities}}

\begin{figure}[!htbp]
\centering
\includegraphics[width=\textwidth,height=0.82\textheight,keepaspectratio]{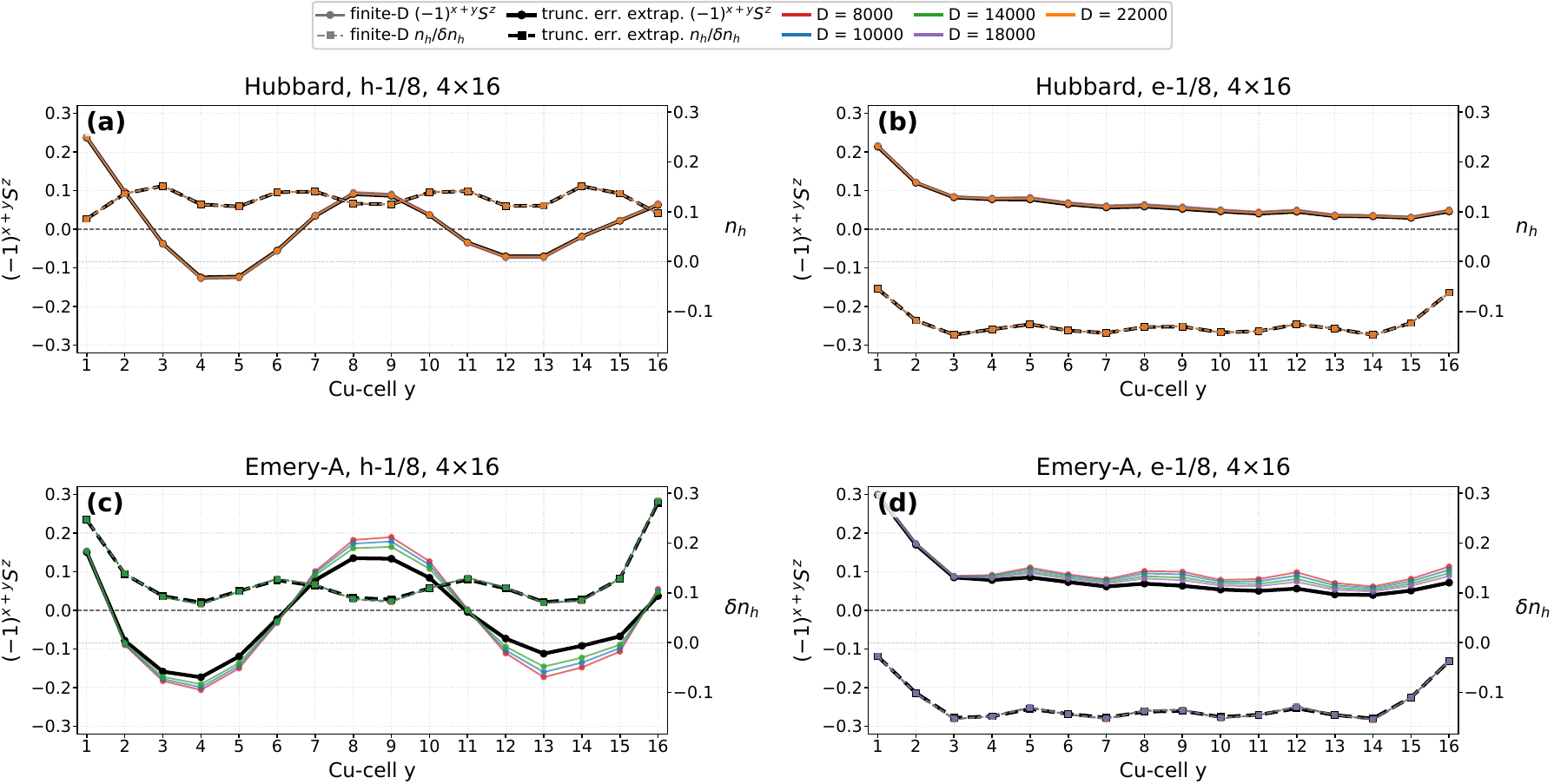}

\caption{Finite-$D$ staggered-spin-density and hole-density curves and their extrapolations to zero truncation error limit, averaged along the periodic direction, for the $4\times16$ states in Fig.~2 of the main text. Panels (a,b) show Hubbard and panels (c,d) Emery-A results at $1/8$ hole and electron doping, respectively. Thin colored staggered-spin-density and hole-density curves show finite-$D$ results, and the corresponding black curves show the extrapolations used in Fig.~2.}
\label{fig:sm-mn-profile-416-finiteD}
\end{figure}

\begin{figure}[!htbp]
\centering
\includegraphics[width=\textwidth,height=0.82\textheight,keepaspectratio]{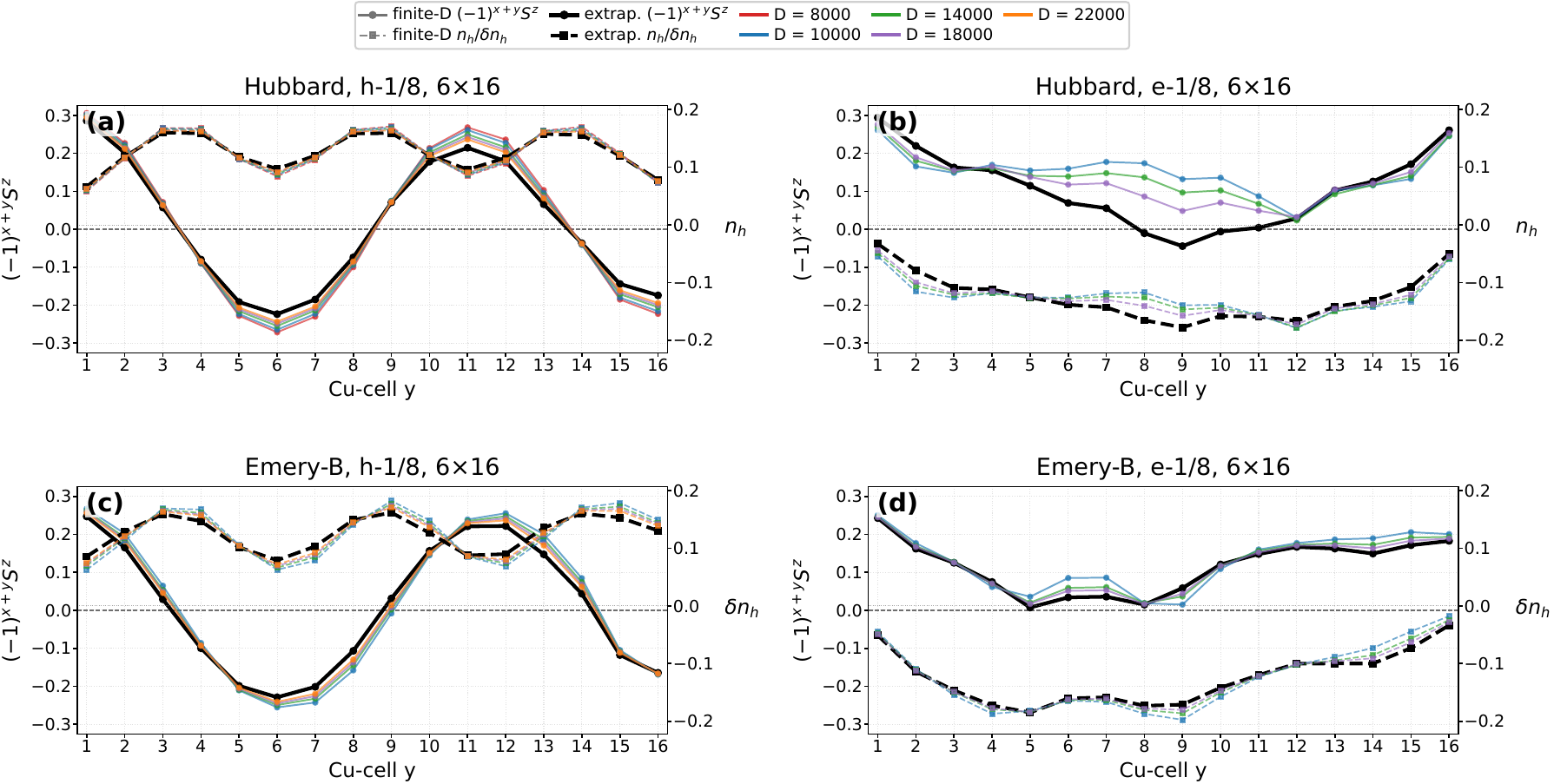}

\caption{Finite-$D$ and extrapolated staggered-spin-density and hole-density curves, averaged along the periodic direction, for the $6\times16$ states in Fig.~3 of the main text. Panels (a,b) show Hubbard and panels (c,d) Emery-B results at $1/8$ hole and electron doping, respectively. Thin colored staggered-spin-density and hole-density curves show finite-$D$ results, and the corresponding black curves show the extrapolated results used in Fig.~3.}
\label{fig:sm-mn-profile-616-finiteD}
\end{figure}

\begin{figure}[!htbp]
\centering
\includegraphics[width=\textwidth,height=0.82\textheight,keepaspectratio]{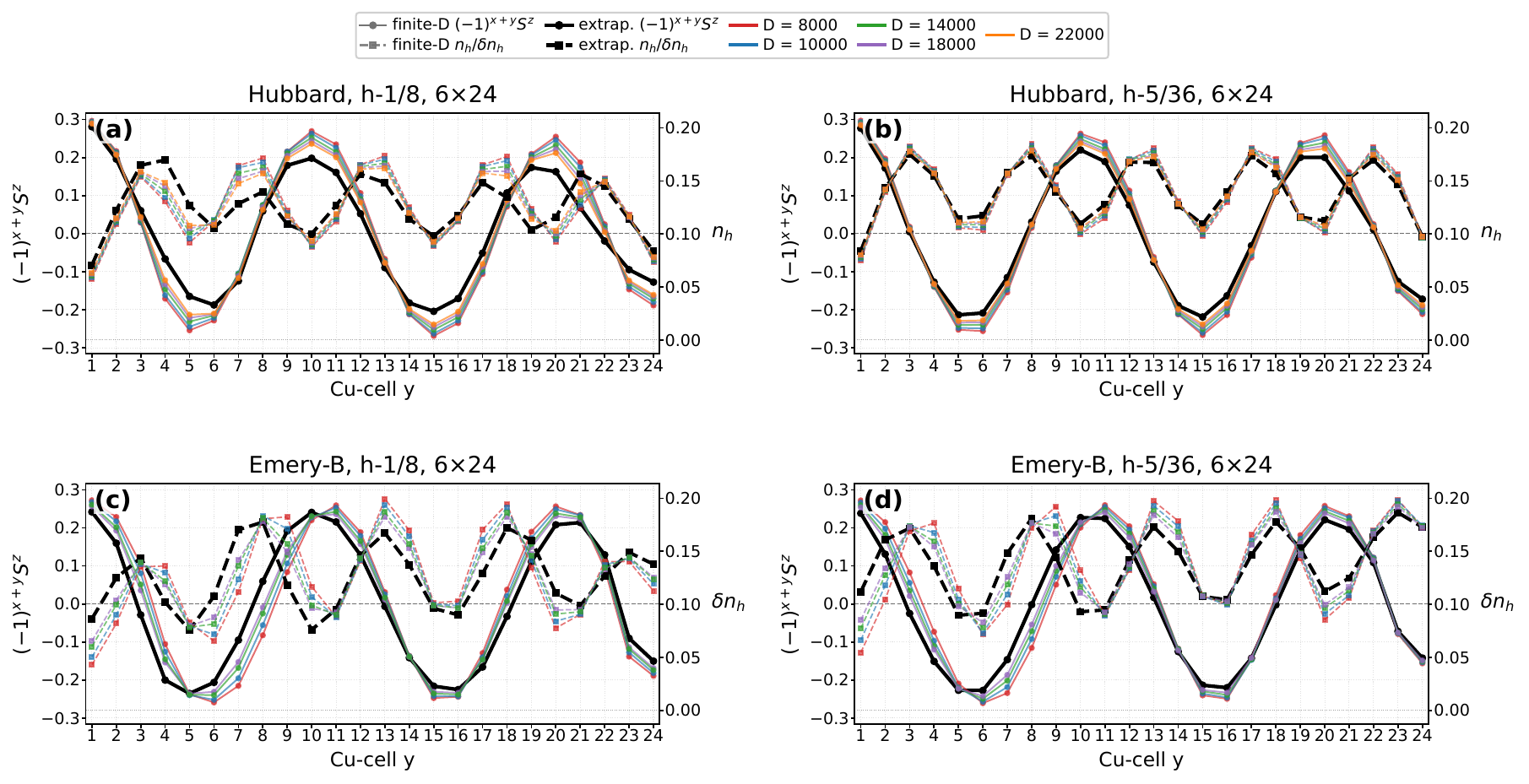}

\caption{Finite-$D$ staggered-spin-density and hole-density curves and their extrapolations to zero truncation error limit, averaged along the periodic direction, for the $6\times24$ states in Fig.~\ref{fig:sm-long6-density-comparison}. Panels (a,b) show Hubbard results at $1/8$ and $5/36$ hole doping, respectively, and panels (c,d) show the corresponding Emery-B results. These states have $3/5$- and $2/3$-filled stripes, respectively.}
\label{fig:sm-mn-profile-624-finiteD}
\end{figure}

{
Figures~\ref{fig:sm-mn-profile-416-finiteD}, \ref{fig:sm-mn-profile-616-finiteD}, and \ref{fig:sm-mn-profile-624-finiteD} collect the finite-$D$ staggered-spin-density and hole-density curves and the selected
extrapolations underlying Figs.~2 and 3 of the main text and Fig.~\ref{fig:sm-long6-density-comparison}, respectively.
The same color denotes a given $D$ in the density curves (Figs.~S15--S17) and pairing curves (Figs.~S19--S21). The staggered-spin-density and hole-density curves are averaged along the periodic direction; thin colored curves
show finite-$D$ data and black curves show the extrapolated results. In Fig.~\ref{fig:sm-mn-profile-616-finiteD}, panels (b,d) include
$D=10000,14000,18000$. For panel (d), all 294 orbital entries are extrapolated
point by point relative to the matched half-filled Emery-B state with
$N_h=96$ and $D=8000$. The CuO$_2$-cell sum assigns full weight to each
outer-edge $O_y$ orbital and half weight to each shared interior $O_y$
orbital, giving $L_x\sum_y\delta n_h^{\rm cell}(y)=-12$ for every electron-doped
hole-density curve shown.
}

\clearpage

\section{Pairing correlations}

\subsection{\texorpdfstring{Comparison on $6\times24$ cylinders}{Comparison on 6x24 cylinders}}

\begin{figure}[!htbp]
\centering
\includegraphics[width=\textwidth,height=0.52\textheight,keepaspectratio]{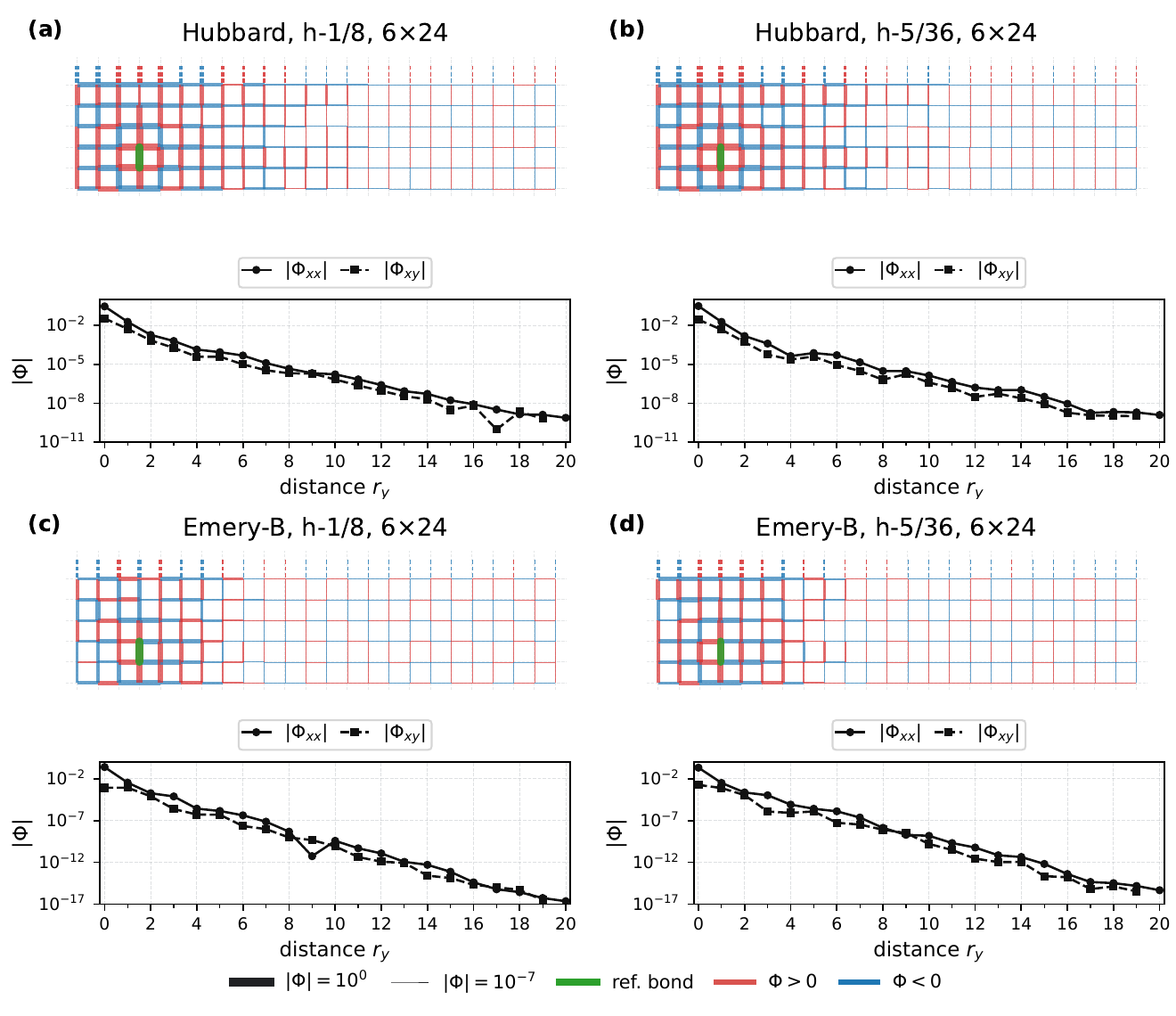}
\caption{Pairing correlations on $6\times24$ cylinders.
Panels (a,b) show the $t'$-Hubbard model at $1/8$ and $5/36$ hole doping,
respectively; panels (c,d) show the corresponding Emery-B results.
As in Fig.~5 of the main text, the upper plots show signed pair
correlations relative to the green $x$-oriented bond, and the lower plots
show $|\Phi_{xx}|$ and $|\Phi_{xy}|$. Red and blue bonds denote positive
and negative values; the upper dashed bonds denote periodic boundary
connections. The $5/36$-doped $2/3$ IPS states show more regular pairing correlation curves than the selected $1/8$-doped $3/5$ NIPS states, with relative
signs consistent with ordinary $d$-wave pairing.}
\label{fig:sm-long6-pairing-comparison}
\end{figure}

Figure~\ref{fig:sm-long6-pairing-comparison} compares the Hubbard and Emery-B
pairing correlations at $1/8$ and $5/36$ hole doping. The better-converged $2/3$ IPS states show more regular
pairing correlation curves than the selected $3/5$ NIPS states, with
relative signs consistent with ordinary $d$-wave pairing. The complementary
$y$-reference maps are shown in Fig.~\ref{fig:sm-pair-624-config-refy-2x2}.

\subsection{\texorpdfstring{Finite-$D$ pairing correlations}{Finite-D pairing correlations}}

Figures~S19, S20, and S21 show $\Phi_{xx}$, $\Phi_{xy}$, $\Phi_{yx}$, and $\Phi_{yy}$ on $4\times16$, $6\times16$, and $6\times24$ cylinders, respectively. Colored curves show the finite-$D$ magnitudes included in the fits; black curves show their zero-truncation-error extrapolations. Upward/downward triangles indicate positive/negative signs. All channels use reference-first indices and singlet operators normalized by $1/\sqrt{2}$. Distances $r_y$ are in lattice spacings (Cu--Cu spacings for Emery). For $6\times16$ (Fig.~S20), electron doping uses $D=8000,10000,14000,18000$, with an additional $D=22000$ at hole doping; the Cu reference bonds are $(4,8)$--$(6,8)$ for $x$ and $(4,8)$--$(4,10)$ for $y$. For $6\times24$ (Fig.~S21), the $1/8$- and $5/36$-doped sectors are $N_e=126,124$ for Hubbard and $N_h=162,164$ for Emery-B, respectively.

\begin{figure}[p]
\centering
\includegraphics[width=\textwidth,height=0.88\textheight,keepaspectratio]{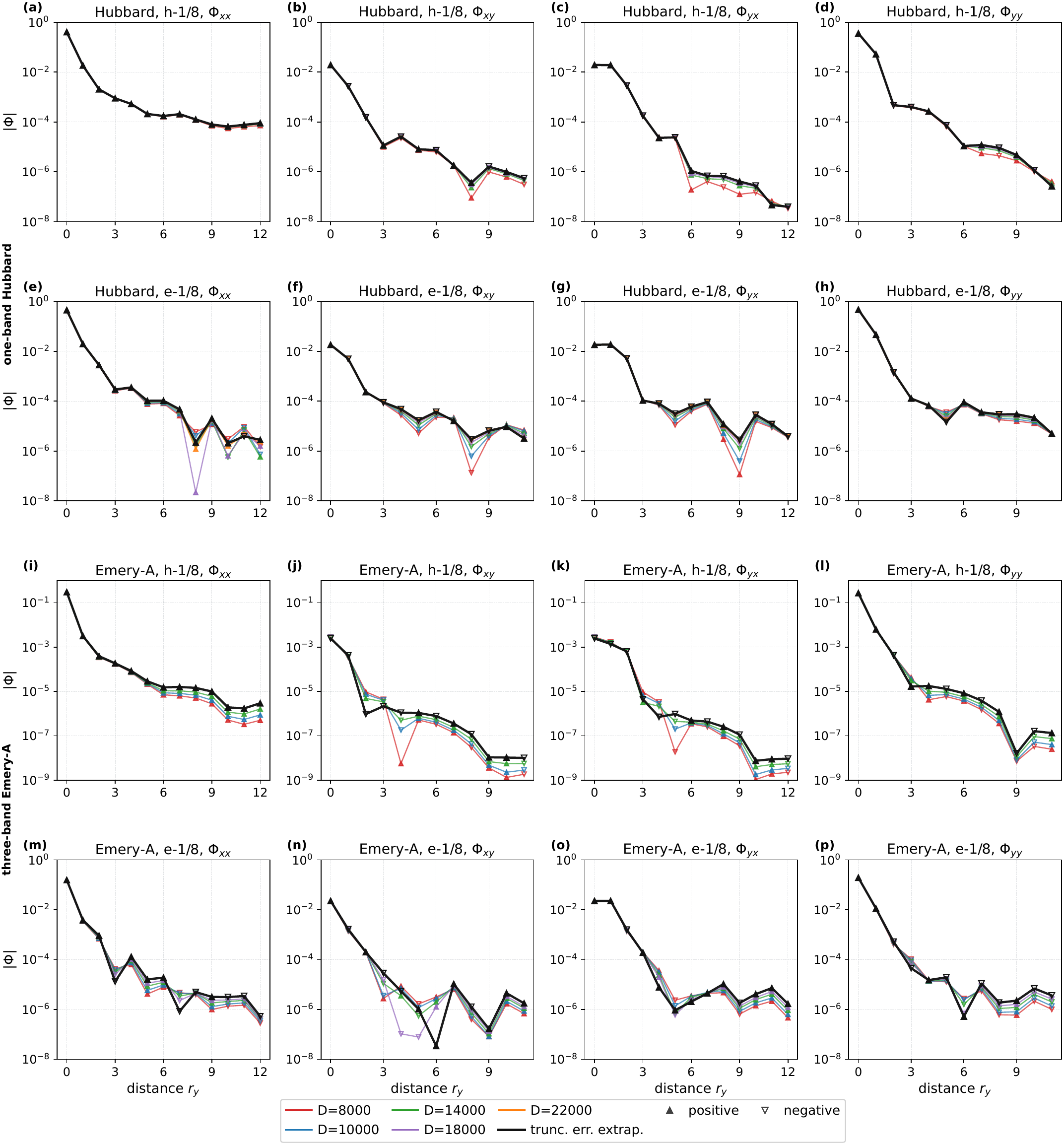}

\caption{Finite-$D$ and extrapolated real-space pairing correlations on $4\times16$ cylinders, underlying Fig.~5 of the main text and Fig.~\ref{fig:sm-pair-416-config-refy-2x2}. The first and second rows show Hubbard results at $1/8$ hole and electron doping, and the third and fourth rows show the corresponding Emery-A results. The four columns show $\Phi_{xx}$, $\Phi_{xy}$, $\Phi_{yx}$, and $\Phi_{yy}$, respectively. Only finite-$D$ pairing correlation curves included in the corresponding extrapolation are shown.}
\label{fig:sm-pair-416-line-finiteD-4x2}
\end{figure}

\begin{figure}[p]
\centering
\includegraphics[width=\textwidth,height=0.84\textheight,keepaspectratio]{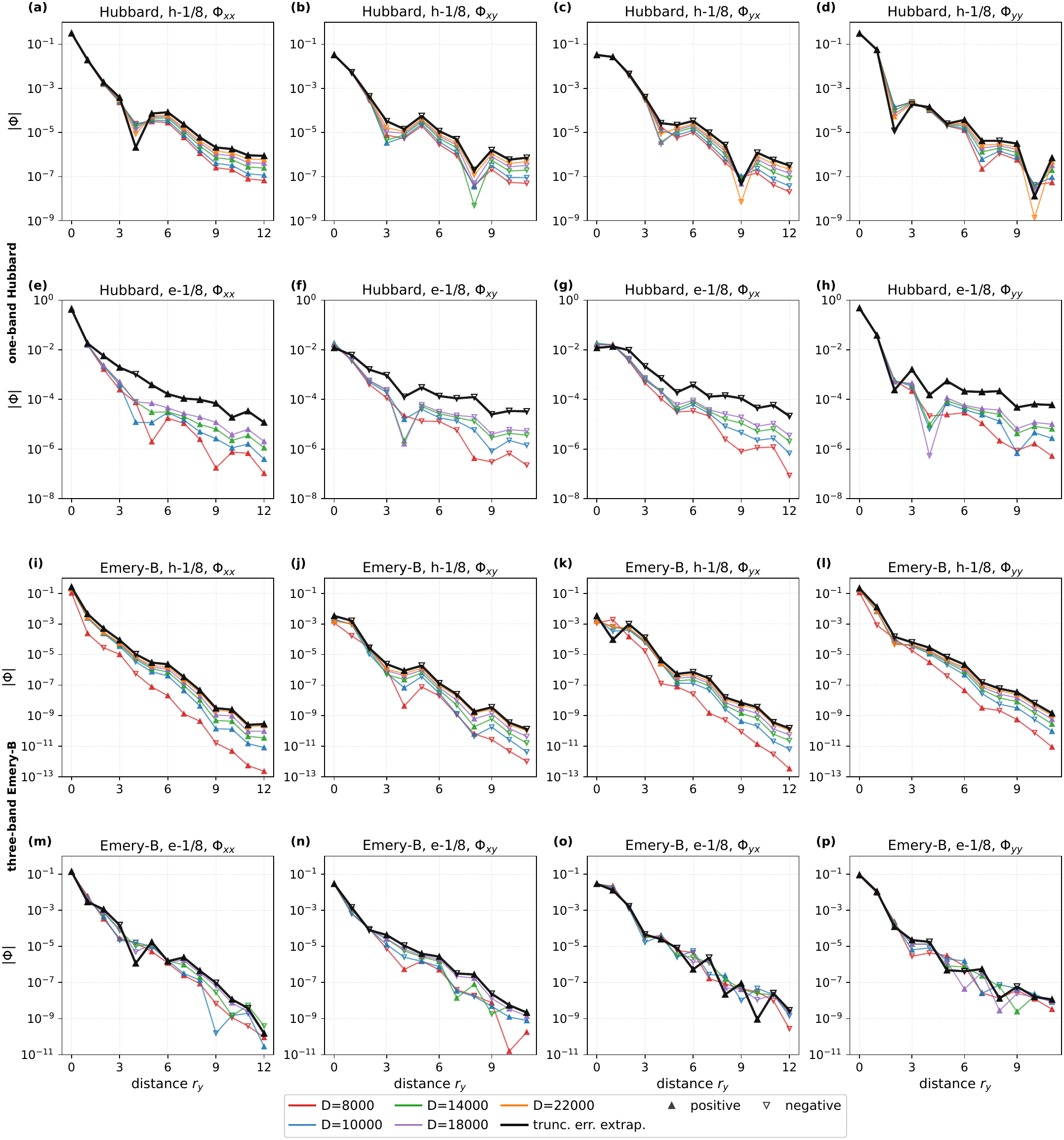}

\caption{Finite-$D$ and extrapolated real-space pairing correlations on $6\times16$ cylinders, underlying Fig.~6 of the main text and Fig.~\ref{fig:sm-pair-616-config-refy-2x2}. The first and second rows show Hubbard results at $1/8$ hole and electron doping, and the third and fourth rows show the corresponding Emery-B results. The four columns show $\Phi_{xx}$, $\Phi_{xy}$, $\Phi_{yx}$, and $\Phi_{yy}$, respectively. Only finite-$D$ pairing correlation curves included in the corresponding extrapolation are shown.}
\label{fig:sm-pair-616-line-finiteD-4x2}
\end{figure}

\begin{figure}[p]
\centering
\includegraphics[width=\textwidth,height=0.88\textheight,keepaspectratio]{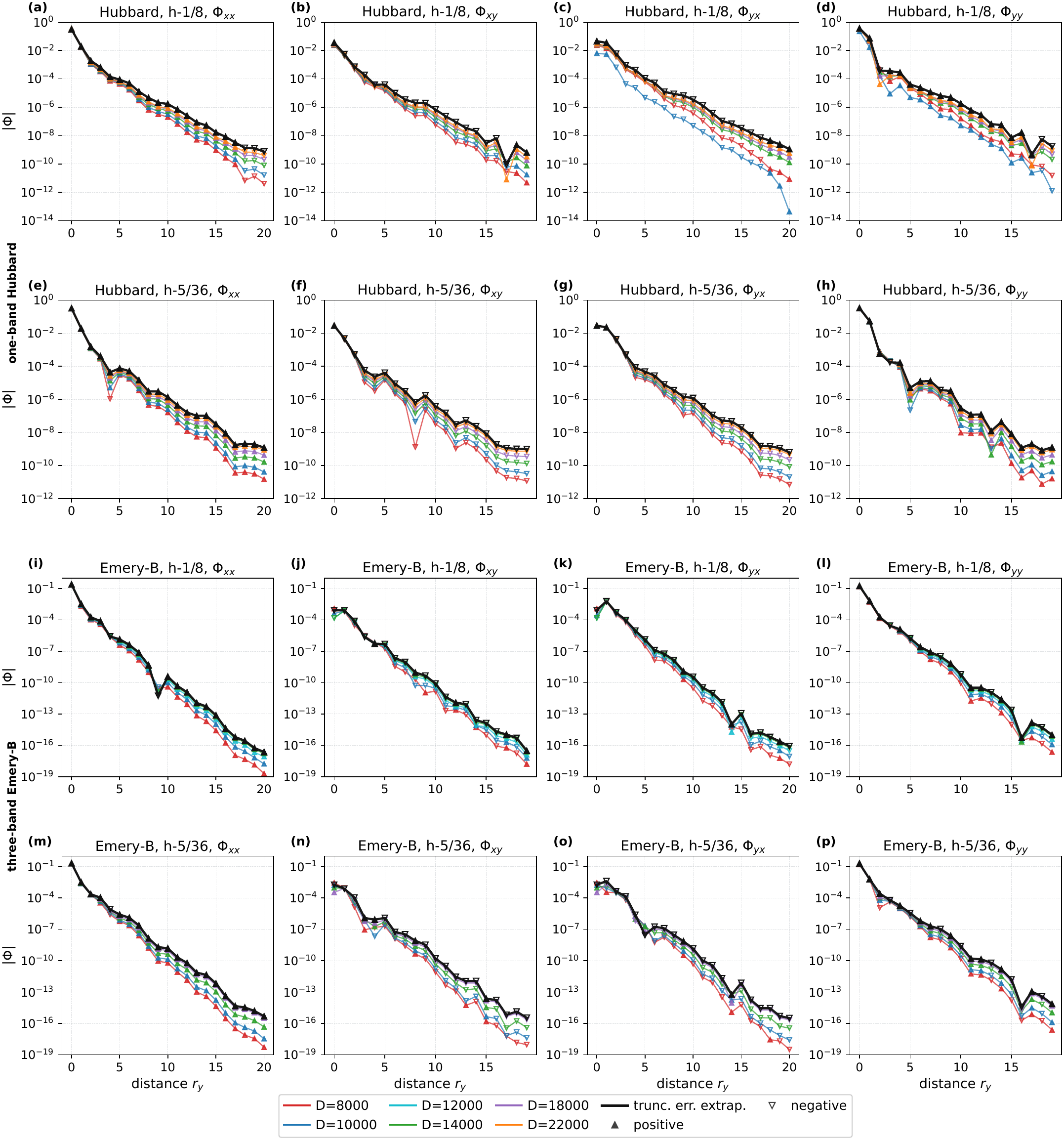}
\caption{Finite-$D$ and extrapolated real-space pairing correlations on hole-doped $6\times24$ cylinders, underlying Fig.~\ref{fig:sm-long6-pairing-comparison} and Fig.~\ref{fig:sm-pair-624-config-refy-2x2}. The first and second rows show Hubbard results at $1/8$ and $5/36$ hole doping, and the third and fourth rows show the corresponding Emery-B results. The four columns show $\Phi_{xx}$, $\Phi_{xy}$, $\Phi_{yx}$, and $\Phi_{yy}$, respectively. Only finite-$D$ pairing correlation curves included in the corresponding extrapolation are shown.}
\label{fig:sm-pair-624-line-finiteD-4x2}
\end{figure}

\clearpage
\subsection{\texorpdfstring{Real-space pairing maps for a $y$-oriented reference}{Real-space pairing maps for a y-oriented reference}}

\begin{figure}[!htbp]
\centering
\includegraphics[width=\textwidth,height=0.56\textheight,keepaspectratio]{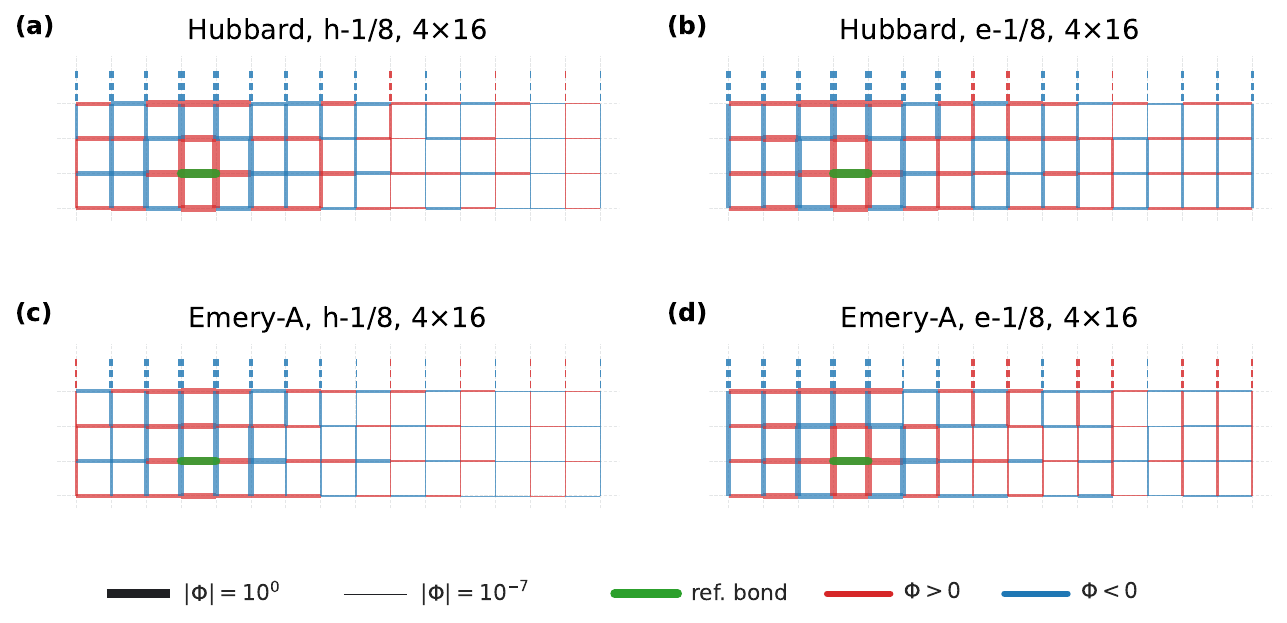}

\caption{Real-space pairing maps for a $y$-oriented reference on $4\times16$ cylinders. Panels (a,b) show Hubbard and panels (c,d) Emery-A results at $1/8$ hole and electron doping, respectively. The upper dashed $x$ bonds denote the periodic boundary connections. Together with Fig.~5 of the main text, the hole-doped panels support plaquette $d$-wave relative signs. At $1/8$ electron doping, no clear pairing symmetry can be identified in either model, although their sign patterns are similar.}
\label{fig:sm-pair-416-config-refy-2x2}
\end{figure}

\begin{figure}[!htbp]
\centering
\includegraphics[width=\textwidth,height=0.58\textheight,keepaspectratio]{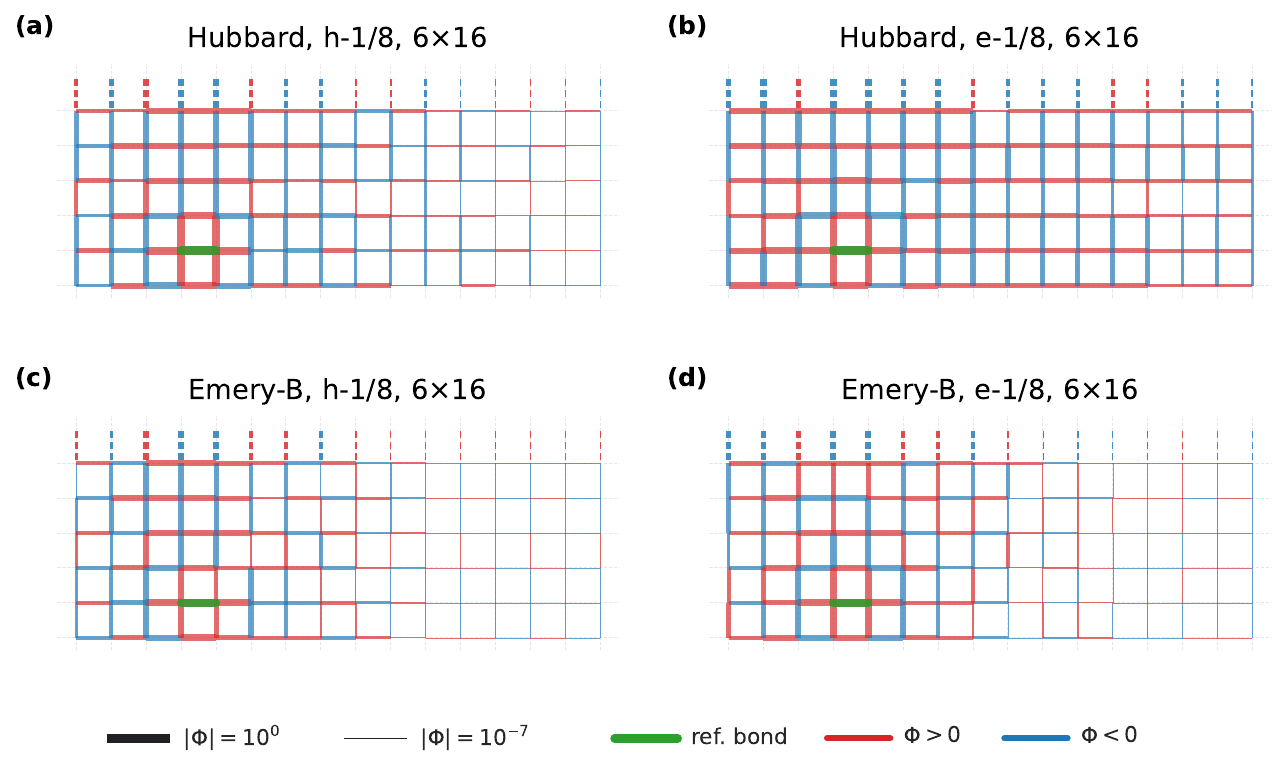}

\caption{Real-space pairing maps for a $y$-oriented reference on $6\times16$ cylinders. Panels (a,b) show Hubbard and panels (c,d) Emery-B results at $1/8$ hole and electron doping, respectively. The upper dashed $x$ bonds denote the periodic boundary connections. Together with Fig.~6 of the main text, all panels show relative signs consistent with $d_{x^2-y^2}$.}
\label{fig:sm-pair-616-config-refy-2x2}
\end{figure}

\begin{figure}[!htbp]
\centering
\includegraphics[width=\textwidth,height=0.56\textheight,keepaspectratio]{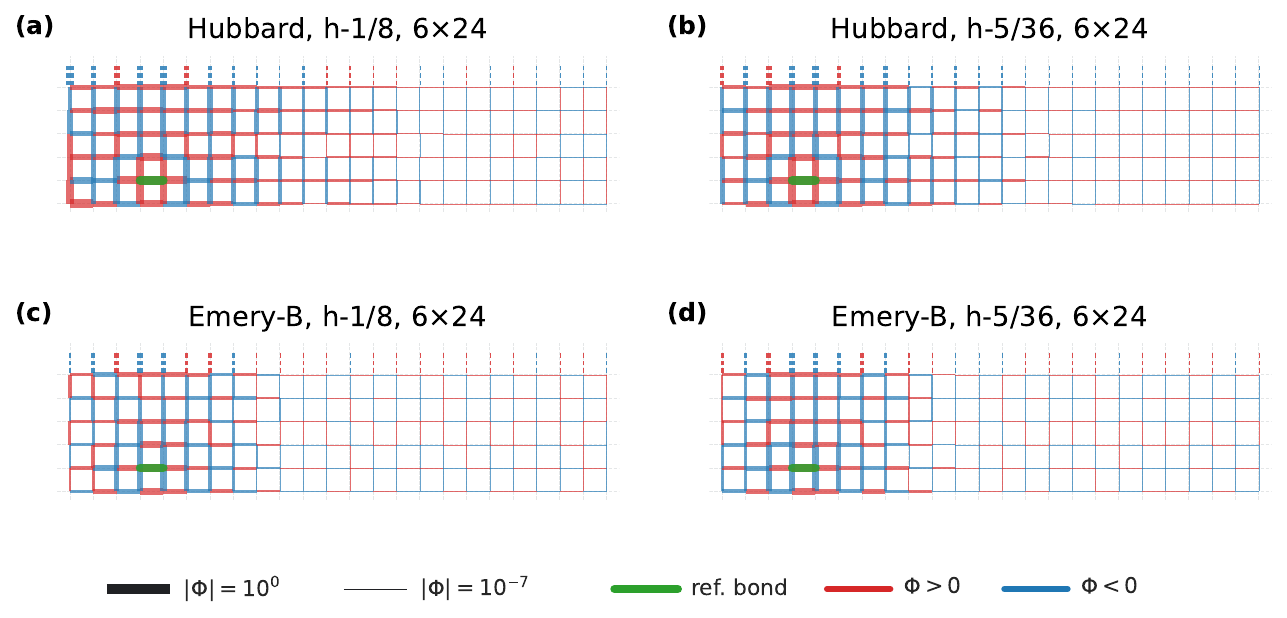}

\caption{Real-space pairing maps for a $y$-oriented reference on hole-doped $6\times24$ cylinders. Panels (a,b) show Hubbard and panels (c,d) Emery-B results at $1/8$ and $5/36$ hole doping, respectively. The upper dashed $x$ bonds denote the periodic boundary connections. Together with Fig.~\ref{fig:sm-long6-pairing-comparison}, all panels show relative signs consistent with $d_{x^2-y^2}$.}
\label{fig:sm-pair-624-config-refy-2x2}
\end{figure}

{
Figures~\ref{fig:sm-pair-416-config-refy-2x2}, \ref{fig:sm-pair-616-config-refy-2x2}, and \ref{fig:sm-pair-624-config-refy-2x2} complement Figs.~5 and 6 of the main text and Fig.~\ref{fig:sm-long6-pairing-comparison},
respectively, by changing the reference orientation from $x$ to $y$.
They use the extrapolations documented in Figs.~\ref{fig:sm-pair-416-line-finiteD-4x2}, \ref{fig:sm-pair-616-line-finiteD-4x2}, and \ref{fig:sm-pair-624-line-finiteD-4x2},
respectively. The green bond marks the reference bond, and red and blue bonds denote
opposite relative signs. As in the main text, bond width scales linearly
with $\log_{10}|\Phi|$ for $10^{-7}\leq|\Phi|\leq10^0$ and is clipped to
the endpoint widths outside this range.
}

\clearpage
\section{VMC and DMRG energy comparison}

Table~\ref{tab:sm-vmc-dmrg-energy} compares the VMC total energies with the
extrapolated DMRG total energies for the systems shown in Figs.~2 and 3 of the
main text and Fig.~\ref{fig:sm-long6-density-comparison}.

\begin{table}[!htbp]
\centering
\caption{VMC and extrapolated DMRG total energies. We define
$\Delta E=E_{\mathrm{VMC}}-E_{\mathrm{DMRG}}^{\mathrm{ext}}$ and
$\delta_E=\Delta E/|E_{\mathrm{DMRG}}^{\mathrm{ext}}|$.}
\label{tab:sm-vmc-dmrg-energy}
\begin{ruledtabular}
\begin{tabular}{lrrrr}
System & $E_{\mathrm{VMC}}$ & $E_{\mathrm{DMRG}}^{\mathrm{ext}}$
& $\Delta E$ & $\delta_E$ (\%) \\
\hline
$4\times16$ Hubbard h-$1/8$ & $-47.227184$ & $-48.173249$ & $0.946065$ & $1.964$ \\
$4\times16$ Hubbard e-$1/8$ & $13.572514$ & $12.859760$ & $0.712754$ & $5.543$ \\
$4\times16$ Emery-A h-$1/8$ & $-54.126538$ & $-55.713282$ & $1.586743$ & $2.848$ \\
$4\times16$ Emery-A e-$1/8$ & $-67.761284$ & $-69.374677$ & $1.613393$ & $2.326$ \\
$6\times16$ Hubbard h-$1/8$ & $-69.316558$ & $-70.822306$ & $1.505748$ & $2.126$ \\
$6\times16$ Hubbard e-$1/8$ & $22.026379$ & $20.518884$ & $1.507495$ & $7.347$ \\
$6\times16$ Emery-B h-$1/8$ & $-123.408405$ & $-125.133321$ & $1.724915$ & $1.378$ \\
$6\times16$ Emery-B e-$1/8$ & $-120.682298$ & $-121.805233$ & $1.122935$ & $0.922$ \\
$6\times24$ Hubbard h-$1/8$ & $-104.190949$ & $-106.962343$ & $2.771394$ & $2.591$ \\
$6\times24$ Hubbard h-$5/36$ & $-107.655237$ & $-109.890505$ & $2.235268$ & $2.034$ \\
$6\times24$ Emery-B h-$1/8$ & $-185.173540$ & $-187.545067$ & $2.371527$ & $1.265$ \\
$6\times24$ Emery-B h-$5/36$ & $-184.256820$ & $-186.844062$ & $2.587242$ & $1.385$ \\
\end{tabular}
\end{ruledtabular}

\end{table}